\documentclass{iopjournal}

\usepackage[T1]{fontenc}
\usepackage{lmodern}
\usepackage{amsmath,amssymb}
\usepackage{array,longtable}
\usepackage{cite}
\usepackage{microtype}

\makeatletter
\renewcommand{\articletype}[1]{{\vspace*{-8mm}\noindent \Large \sf Journal of Physics: Complexity}
\vspace*{8mm} \noindent\reversemarginpar
\marginpar{\vspace{-3mm} {\color{gray}\hrule} \ \\ Crossmark\\ {\color{gray}\hrule} \ \\ \tiny {\sf RECEIVED} {\small \\ dd Month yyyy}\\ \\ {\sf REVISED} {\small \\ dd Month yyyy}}{\scriptsize \sf{\bfseries \MakeUppercase{#1}}}}
\renewcommand\subsubsection{\@startsection{subsubsection}{3}{\z@}%
  {-3.25ex\@plus -1ex \@minus -.2ex}%
  {1sp}%
  {\reset@font\normalsize\itshape\raggedright}}
\makeatother

\begin{document}

\articletype{Paper}

\title{Macroeconomic Dynamics Modeled by Transonic Hydrodynamics of a Rotating Disk: Business Cycles, Asset Bubbles, and Liquidity Crises}

\author{Keiichi Wada$^{1,*}$\orcid{0000-0002-8779-8486}}

\affil{$^1$Graduate School of Science and Engineering, Kagoshima University, Korimoto, Kagoshima 890-0065, Japan}
\affil{$^*$Author to whom any correspondence should be addressed.}

\email{wada@astrophysics.jp}

\keywords{compressible econohydrodynamics (CEHD), transonic flow, rotating accretion disk, epicyclic oscillations, business cycles, asset bubbles, liquidity crises, accretion shock waves}

\begin{abstract}
We investigate how far three macroeconomic phenomena---medium-term business cycles of roughly 8--10 yr, asset bubbles under stable consumer prices, and abrupt liquidity crises---can be unified by a minimal conservation-law model. We represent economic risk space as a disk extending from the safe banking sector at the center to high-risk asset markets at large radii, and treat circulating money as a compressible fluid whose finite sound speed is the propagation speed of price adjustment; we call this framework compressible econohydrodynamics (CEHD). The local price is the ratio of money density to a bounded real supply capacity. Borrowing interest rates pull funds toward the banking sector, whereas firms' closed-loop commercial circulation acts as angular momentum and confines funds to an equilibrium production ring. The model exhibits three dynamical regimes. First, business cycles emerge as radial epicyclic oscillations of the ring; their period equals firm-level capital turnover in the zero-pressure limit and is lengthened by fluid pressure, anharmonicity, and low interest rates. Second, low interest rates or a surge in commercial turnover shift the ring outward and drive a transonic expansion that removes the outer sonic barrier, inflating asset prices while consumer prices stay stable. Third, monetary tightening or credit stress drives a supersonic inward capital flight that decelerates discontinuously at an accretion shock, where money flow slows and short-term funding pressure jumps: a liquidity crisis. An inverse-distance central potential already yields all three regimes qualitatively, while a screening length, representing the finite reach of bank credit monitoring, sets their quantitative scales. We verify these regimes and their screening-length dependence with conservative one-dimensional Euler simulations and steady transonic phase-plane analysis. The formulation makes the numerical methods of astrophysical fluid dynamics applicable to macroeconomic problems.
\end{abstract}

\section{Introduction}
A modern economy is a many-body system of firms, households, and banks coupled through commercial trade and credit contracts, exhibiting qualitatively distinct collective motions across changing environments. Normal business fluctuations are irregular superpositions of diverse disturbances, yet US macroeconomic cyclical series such as investment-to-GDP and log hours worked per capita display a broad spectral hump centered around periods of roughly 9.5 yr \cite{ref01}. By contrast, asset-price and credit imbalances can build up in high-risk markets such as real estate or equities even while consumer-price inflation remains stable \cite{ref02}, and such asset surges have appeared during technological booms as well as prolonged monetary easing. Once interest-rate hikes or credit stress cross a threshold, however, capital retreats rapidly from risky markets into cash, bank settlement deposits, and short-term sovereign bills, straining or freezing short-term interbank funding markets and depressing real economic activity.

Since the 2008 global financial crisis, active debate has surrounded how macroeconomic models connect small tranquil fluctuations to abrupt crises. Mainstream macroeconomic models typically apply first-order perturbation (linearization) around a steady equilibrium state or growth trend\footnote{\textbf{Dynamic Stochastic General Equilibrium (DSGE)} models; the benchmark applications cited here apply first-order (\textbf{log-linear}) expansions in logarithmic variables around a deterministic steady state \cite{ref03} or steady-growth trend (\textbf{balanced growth path}) \cite{ref04} (the borrowing-cost spread over safe rates is termed the \textbf{external finance premium} in the financial-accelerator literature).}; for example, Christiano et al. \cite{ref03} fit a linearized model to observed responses following a monetary-policy shock, while Smets and Wouters \cite{ref04} reproduce macroeconomic time series by driving a linearized model with seven types of external random shocks. Internal credit-market feedback has also been modeled---when falling borrower net worth widens borrowing-cost spreads (analyzed in linearized form in \cite{ref05}) or when collateral prices and borrowing limits interact \cite{ref06}---while Brunnermeier and Sannikov \cite{ref07} solve global nonlinear dynamics in continuous time to capture tranquil and crisis regimes within a single nonlinear framework.

At the same time, encoding tens of thousands of behavioral rules and institutional details into large-scale agent-based simulations risks replacing a complex phenomenon with an opaque black box, obscuring which conservation laws govern macroscopic transitions. Our methodological premise is that adding numerous frictions and unobserved shocks can obscure the collective mechanisms of interest; following a classical theoretical-physics strategy, we instead ask \textbf{whether spatial transport and finite propagation speeds in a minimal conservation-law geometry can generate an additional mechanism for quasi-periodic oscillations and abrupt macroeconomic transitions}.

Low-dimensional nonlinear differential equations and continuum or fluid analogies have been explored along several lines in economics and econophysics. Examples include Minsky's financial instability hypothesis \cite{ref08} and its nonlinear dynamical ODE formulations \cite{ref09,ref10}; Fisher's hydrostatic representation of market equilibrium \cite{ref11} and Phillips's hydraulic dynamic economic model \cite{ref12} (later known as MONIAC); linearized wave models on a multi-rating risk space \cite{ref13}, incompressible Navier--Stokes models of money velocity \cite{ref14}, and Navier--Stokes models of systemic liquidity flows \cite{ref15}; kinetic models deriving hyperbolic Euler equations on a propensity coordinate from wealth moments \cite{ref16}; and ``thermal macroeconomics'' constraining feasible exchanges through an axiomatic entropy function \cite{ref17}. We have not identified a model among the studies reviewed here that jointly addresses all four phenomena below within a single low-dimensional conservation system without exogenous periodic forcing or imposed regime switches:

\begin{enumerate}
\item \textbf{A medium-term (roughly 9--10 yr) spectral hump within irregular business fluctuations and potential elongation at low interest rates}:
Real business fluctuations do not follow a clockwork sine wave. Within their continuous spectrum, however, US macroeconomic series exhibit a \textbf{broad local hump around periods of roughly 9--10 yr} \cite{ref01}\footnote{Corresponding to classical Juglar waves: while many detrended economic series share a similar overarching spectral shape \cite{ref18}, US series such as log per capita nonfarm business hours show a local peak near 38 quarters ($\approx 9.5\text{ yr}$, within an 8--12.5 yr band) \cite{ref01} (separately, the 2009--2020 US expansion lasted a record 128 months in NBER chronology).}---longer than the multiyear timescale over which individual firms circulate productive capital in our baseline calibration---while recent low-interest-rate decades also saw unusually long expansions.
\item \textbf{Two types of asset-price surges---under low interest rates and under normal interest rates during technological booms---coexisting with stable consumer prices}:
While everyday consumer-price inflation remains stable, asset-price and credit imbalances can build up in specific high-risk markets such as real estate or equities. Moreover, historically such asset surges have occurred not only \textbf{when interest rates were held low}, but also \textbf{during technological booms when policy rates stood at normal levels around 5\%}\footnote{Examples include low-rate booms (late-1980s Japan, mid-2000s US housing) and normal-rate technological booms (the late-1990s US IT boom at Federal Funds target rates of $4.75\%\text{--}6.5\%$).}.
\item \textbf{Saturation of real economic activity under monetary expansion and its switch into price inflation}:
During downturns with idle capacity, injecting money into markets initially stimulates real production and transactions; once equipment and labor utilization approach short-run limits, however, real growth stalls and excess money inflow switches into raising the price level\footnote{\textbf{Potential GDP} estimates sustainable output, while \textbf{demand-pull inflation} denotes price rises when aggregate demand exceeds supply capacity.}.
\item \textbf{Liquidity crises (abrupt flight to safe liquidity, sharp deceleration of money movement, simultaneous short-term funding tightness, and contrasting sectoral reach across episodes)}:
Once interest-rate hikes or credit stress cross a threshold, falling collateral values tighten borrowing constraints and amplify losses alongside distress selling and debt deflation: funds retreat rapidly from risky markets into safe cash and bank deposits, money movement decelerates abruptly, and borrowing premia in short-term interbank markets jump to several to tens of times tranquil levels, freezing wholesale funding\footnote{Panic shifts to safe liquidity (\textbf{flight to quality}) interact with collateral amplification \cite{ref06} and debt deflation \cite{ref19}; short-term interbank spreads (TED, 3-month LIBOR--OIS) jumped from $\sim 10\text{--}35\text{ bp}$ in tranquil periods to $110\text{--}140\text{ bp}$ ($\approx 3\text{--}14\times$) in March 2020 and $365\text{--}465\text{ bp}$ ($\approx 10\text{--}47\times$) in October 2008 (treated here as a measurement hypothesis for $p_2/p_1$).}. Moreover, historical tightening episodes diverge starkly in where distress stops---ranging from smooth soft landings, to localized asset-market sell-offs that leave banking settlement intact (such as the 2000--2001 IT-equity crash), to corporate bond/commercial-paper crunches, to full systemic interbank freezes (such as autumn 2008).
\end{enumerate}
Why existing models have struggled to address these four phenomena together becomes clear from a physical-modeling perspective. First, it has remained unclear what spatial dynamics could generate a medium-term oscillation timescale longer than underlying capital circulation and how lower borrowing rates would alter that period. Second, one-sector aggregate models lacking a spatial risk coordinate (analogous to \textbf{one-zone models} in astrophysics) cannot separate tranquil consumer-goods markets from surging high-risk asset markets, while a fixed interest-rate threshold alone cannot account for productivity-driven outflows under normal policy rates. Third, most prior hydraulic and fluid analogies do not couple money transport to a physical upper limit on real production capacity, leaving sonic flow choking and capacity saturation unseparated in the equations of motion. Fourth, smooth diffusion or linear relaxation in one-zone models cannot form spontaneous discontinuous fronts (shock waves) or predict from conservation laws \textbf{which economic sector (asset markets, corporate production, or interbank settlement) a crisis freeze strikes and how strongly funding pressure jumps as borrowing rates and risk tolerance vary}. A crucial terminological distinction should be noted here for economists: whereas an \textit{``economic shock''} in macroeconomics (e.g. in DSGE models) denotes an exogenous stochastic impulse applied from outside the equations, a hydrodynamic \textbf{\textit{``shock wave''}} (or \textit{accretion shock}) in this paper is an \textbf{endogenous spatial discontinuity} that forms spontaneously inside the conservation laws---without requiring a large external impulse---once flow speed exceeds the sound speed of market price adjustment, manifesting economically as a liquidity crisis.

In this paper, we show that introducing three simple assumptions---\textbf{(i) treating circulating money as a compressible fluid with a finite sound speed (the propagation speed of price adjustment) on a risk coordinate extending outward from the banking sector, (ii) representing borrowing interest rates as an attractive central potential pulling funds toward the banking sector, and (iii) representing firms' closed-loop commercial circulation as rotational motion carrying angular momentum}---allows standard astrophysical fluid theories of \textbf{transonic flows and rotating accretion disks} \cite{ref20,ref21,ref22,ref23,ref24,ref25,ref26} to be applied to economic phenomena, providing a unified new approach to at least the four macroeconomic phenomena (Phenomena 1--4) listed above. We refer to this framework as \textbf{Compressible Econohydrodynamics (CEHD)}.

The remainder of the paper is organized as follows. \textbf{Section 2} defines the variables and governing equations of CEHD and derives transonic choking and Rankine--Hugoniot shock relations in non-rotating flows. \textbf{Section 3} formulates an axisymmetric rotating economic disk under a minimal inverse-distance borrowing potential, showing analytically that rotation and compressibility alone generate transonic O--X phase geometry, medium-term business cycles as pressure-elongated radial epicyclic oscillations, and dual-pathway bubble bifurcations. \textbf{Section 4} presents concrete applications of the axisymmetric rotating economic disk model: incorporating the finite reach of direct bank credit monitoring in distant speculative markets (credit-monitoring screening length $r_s$), it examines damped ring oscillations, outward ring shift and transonic expansion, and a wall-free supersonic-to-subsonic accretion shock in a conservative 1D Euler simulation (Figure 3), predicts crisis sector localization and funding-pressure jump severity across the radial Mach phase plane $(r/r_0, \mathcal{M}_r)$ (Figure 4, resolving the spatial hierarchy of Phenomenon 4 from localized asset corrections to systemic interbank freezes), while deferring the conservative 1D PDE system, well-balanced numerical scheme, and grid-convergence verification to \textbf{Appendix A} and the systematic sensitivity comparison from $r_s \to \infty$ to finite $r_s$ to \textbf{Appendix B}. \textbf{Section 5} compares CEHD with existing theories and summarizes its novelty, examines stagflation and hyperinflation, and outlines model boundaries alongside a non-adiabatic two-phase extension, and \textbf{Section 6} summarizes our conclusions.

\section{New Physical Concepts (I): Standard Variables of Compressible Econohydrodynamics (CEHD) and Transonic Flow}
To address Phenomena 3 and 4, we first specify the independent variables $(t, r, \phi)$, fluid compressibility (finite arbitrage propagation speed), and the central borrowing-cost potential. Table 1 summarizes all variables, parameters, and dimensions of CEHD.

{\fontsize{8}{10}\selectfont
\begin{longtable}{@{} >{\raggedright\arraybackslash}p{0.21\textwidth} >{\raggedright\arraybackslash}p{0.24\textwidth} >{\raggedright\arraybackslash}p{0.49\textwidth} @{}}
\caption{Independent variables, standard fluid-dynamical variables, and potential parameters in Compressible Econohydrodynamics (CEHD)}\label{tab:1}\\
\hline
\textbf{Standard Fluid Variable} & \textbf{Symbol \& Relation} & \textbf{Economic Definition and Meaning} \\
\hline
\endfirsthead
\multicolumn{3}{@{}l}{\textbf{Table 1.} (\textit{Continued.})}\\
\hline
\textbf{Standard Fluid Variable} & \textbf{Symbol \& Relation} & \textbf{Economic Definition and Meaning} \\
\hline
\endhead
\hline
\endfoot
\hline
\endlastfoot
\textbf{Time variable} & $t$ [unit: $\text{yr}$] & Macroeconomic \textbf{calendar time (physical time)} serving as the common clock for annual effective borrowing rates $i_{\text{eff}}$ [$\text{yr}^{-1}$], multiyear productive capital-circulation period $T_{\text{orb}} = 2\pi/\Omega_0$ (model input), capacity relaxation time $\tau_\eta$ (several quarters), and annual real transaction activity [unit: real goods $\text{yr}^{-1}$] \\
\textbf{Radial coordinate} & $r \in [r_0, \infty)$ & \textbf{Latent informational-uncertainty and illiquidity risk distance from the banking sector at the inner boundary $r_0$} (coarse-grained 1D projection from guaranteed bank deposits/reserves at $r_0$, through bank-monitored real corporate production, to opaque high-risk asset markets where physical supply cannot be expanded quickly in the short run) \\
\textbf{Azimuthal coordinate (\S{}3)} & $\phi \in [0, 2\pi)$ & \textbf{Phase angle along the closed commercial supply-chain loop} (``input purchase $\to$ production $\to$ sales $\to$ consumption $\to$ revenue collection'') at a given risk tier ($2\pi$ represents one full commercial circulation cycle) \\
\textbf{Fluid density} & $\rho(\boldsymbol{r}, t)$ & \textbf{Active circulating money density} per unit economic volume (or disk surface area) engaged in settling goods and asset transactions \\
\textbf{Background state density \& ratio} & $\eta(\boldsymbol{r}, t),\ P \equiv \rho / \eta$ & Non-advecting \textbf{real goods supply-capacity density} $\eta$ supported by equipment and labor (with physical ceiling $\eta_*(r)$ concentrated in the intermediate \textbf{real corporate production belt} $r \sim r_{\text{eq}}$). Their ratio $P = \rho/\eta$ defines currency per unit real supply: the \textbf{local consumer-price level} in the corporate belt and the \textbf{asset-price level} in large-$r$ risk-asset markets ($1/P = \eta/\rho$ is local real money-balance density) \\
\textbf{Velocity vector} & $\boldsymbol{v} = (v_r, v_\phi)$ & Spatial transport velocity of circulating money itself (distinct from credit-rating migration speed): radial component $v_r$ represents \textbf{lending/repayment and portfolio reallocation across risk tiers}, while azimuthal component $v_\phi = \ell/r$ (\S{}3) represents \textbf{inter-firm commercial settlement circulation} \\
\textbf{Normalized real flux} & $\boldsymbol{j}_Y \equiv \rho\boldsymbol{v}/P = \eta\boldsymbol{v}$ & Nominal money flux $\rho\boldsymbol{v}$ normalized (divided) by price $P$ into physical goods units, defining \textbf{real transaction flux} (cross-sectional flow $\Phi_Y = \int_S \boldsymbol{j}_Y\cdot d\boldsymbol{S}$ [unit: real goods $\text{yr}^{-1}$] defines a \textbf{real transaction activity index}, proportional to real GDP $Y$ under a stable value-added share) \\
\textbf{Specific internal energy} & $e$ (energy density $\rho e$) & Microscopic random kinetic energy around mean flow $\boldsymbol{v}$. Economically, balance-sheet \textbf{risk-bearing capacity (total credit buffer $\rho e$, or $e$ per unit money)} absorbing valuation uncertainty (write-offs dissipate $\rho e$) \\
\textbf{Temperature} & $T \equiv (\gamma - 1)e$ & Intensive measure of specific internal energy $e$, representing \textbf{market risk tolerance}---how actively individual units of money disperse across diverse risky investments and arbitrage opportunities ($\rho e$ is total market buffer; $T$ is risk tolerance per unit money) \\
\textbf{Pressure} & $p = (\gamma - 1)\rho e = \rho T$ & Isotropic stress generated by random microscopic motion. Economically, crowding stress of funds: in tranquil markets it acts as \textbf{portfolio-diversification pressure} pushing capital out of congested low-yield markets (\textit{portfolio diversification} is standard in finance; \textit{portfolio-diversification pressure} is our model term), whereas downstream of an inward crisis shock its jump $p_2/p_1$ is interpreted observationally as \textbf{short-term funding stress (interbank liquidity spreads; Footnote 5)} \\
\textbf{Specific enthalpy} & $h = e + \dfrac{p}{\rho} = \dfrac{\gamma}{\gamma - 1}T$ & Physically, internal energy $e$ plus pressure-work term $p/\rho$ per unit mass. Economically, \textbf{risk-taking propulsion per unit money}: the sum of an investor's or firm's \textbf{balance-sheet loss-absorbing buffer ($e$)} and the \textbf{yield-seeking push out of crowded low-return markets ($p/\rho = T$)}, driving capital outward against borrowing costs during market overheating (Eq. (8)) \\
\textbf{Total energy density} & $E = \rho e + \frac{1}{2}\rho\lvert\boldsymbol{v}\rvert^2$ & Physically, internal plus bulk kinetic energy per unit volume. Economically, \textbf{combined density of balance-sheet credit buffers ($\rho e$) and directional capital-flow intensity ($\frac{1}{2}\rho\lvert\boldsymbol{v}\rvert^2$)} (one-way reallocation/flight plus commercial turnover): when a sudden bottleneck halts a panic capital flight ($\boldsymbol{v} \downarrow$), its directed rush converts into congested funding stress ($\rho e \uparrow$, Eq. (6)) \\
\textbf{Sound speed} & $c_s = \sqrt{\left(\dfrac{\partial p}{\partial \rho}\right)_s} = \sqrt{\gamma T}$ (isothermal $c_T = \sqrt{T}$) & Propagation speed of pressure waves: not the speed of news, but the \textbf{propagation speed of capital-backed arbitrage and price adjustment} (corresponding in finance to limits of arbitrage \cite{ref27} and slow-moving capital \cite{ref28}; $c_s \to c_T = \sqrt{T}$ as $\gamma \to 1$) \\
\textbf{Mach number} & $\mathcal{M} = \lvert\boldsymbol{v}\rvert / c_s$ & \textbf{Ratio of flow speed to price-adjustment sound speed} ($\mathcal{M}^2 \propto \frac{1}{2}\rho\lvert\boldsymbol{v}\rvert^2 / (\rho e)$): feedback-stabilized subsonic flow ($\mathcal{M} < 1$) versus supersonic flow ($\mathcal{M} > 1$) \\
\textbf{External borrowing potential} & $\Phi(r; i_{\text{eff}}) = -\dfrac{\alpha i_{\text{eff}}}{r}$ (\S{}3 baseline; factor $e^{-r/r_s}$ added in \S{}4) [$r^2 t^{-2}$] & \textbf{Attractive central potential} pulling funds toward the banking sector $r_0$ under effective borrowing rate $i_{\text{eff}}$ [unit: $\text{yr}^{-1}$] (minimal $1/r$ potential in \S{}3; exponential attenuation over finite monitoring reach $r_s$ added in \S{}4; $-\partial\Phi/\partial r < 0$ is inward restoring acceleration) \\
\textbf{Interest-rate coupling strength} & $\alpha i_{\text{eff}}$ [dim: $r^3 t^{-2}$] (constant $\alpha$ [$r^3 t^{-1}$]) & \textbf{Banking-sector capital-attraction strength}, analogous to the gravitational parameter $GM$ in Newtonian gravity (gravitational constant $G$ times central mass $M$); $\alpha > 0$ maps annual borrowing rate $i_{\text{eff}}$ [$\text{yr}^{-1}$] into risk-space acceleration \\
\textbf{Credit-monitoring screening length (\S{}4)} & $r_s$ [dim: $r$] ($r_s \to \infty$ recovers \S{}3) & \textbf{Effective risk-distance reach of direct bank credit monitoring (credit-monitoring screening length)} (introduced and varied systematically in \S{}4): attraction operates across $r \lesssim r_s$ and attenuates exponentially for $r \gg r_s$ \\
\textbf{Specific angular momentum \& centrifugal barrier (\S{}3)} & $\ell \equiv r v_\phi$ [$r^2 t^{-1}$], $+\dfrac{\ell^2}{r^3}$ [$r\,t^{-2}$] & Physically, specific angular momentum $\ell$ and the apparent outward \textbf{centrifugal acceleration (centrifugal barrier)} $+\ell^2/r^3$ arising in the radial equation of motion when inward attraction acts as the centripetal force confining rotating flow to an orbit. Economically, $\ell$ is \textbf{commercial circulation intensity} per unit money, and $+\ell^2/r^3$ represents the \textbf{inertial resistance of ongoing supply-chain commitments} preventing circulating working capital from collapsing into idle bank deposits at $r_0$ (rising sharply as $r \to r_0$ and decaying as $r^{-3}$ at large $r$ where inward borrowing pull dominates; \S{}3.1, Footnote 14; $\Phi_{\text{eff}}(r) = \Phi(r; i_{\text{eff}}) + \dfrac{\ell^2}{2r^2}$) \\
\textbf{Orbital \& radial oscillation periods (\S{}3.2)} & $T_{\text{orb}},\ T_{\text{epi}},\ T_\Psi,\ T_{\text{cycle}}$ [unit: $\text{yr}$] (distinct from bare temperature $T$) & (1) \textbf{$T_{\text{orb}}(r) \equiv 2\pi/\Omega(r) = 2\pi r^2/\ell$} (orbital rotation period): multiyear \textbf{single-loop commercial capital-turnover period} of firms; (2) \textbf{$T_{\text{epi}} \equiv 2\pi/\kappa_0$} (epicyclic period, $\kappa_0 = \sqrt{\Phi_{\text{eff}}''(r_{\text{eq}})}$): \textbf{zero-pressure ($c_T = 0$) radial benchmark period} ($= T_{\text{orb}}(r_{\text{eq}})$ under $1/r^2$ attraction in \S{}3 where $\Omega_{\text{eq}} = \kappa_0$; $> T_{\text{orb}}$ for finite $r_s$ in \S{}4, Eq. (21)); (3) \textbf{$T_\Psi \equiv 2\pi/\kappa_\Psi$} (Eq. (17), $\kappa_\Psi = \sqrt{\Psi''(r_O)}$): \textbf{local radial oscillation period} around $r_O$ incorporating portfolio-diversification pressure $c_T > 0$ ($T_\Psi > T_{\text{orb}}$, Figure 2); (4) \textbf{$T_{\text{cycle}} \equiv 2\pi/\omega_1$} (Eq. (16) on effective ring-confinement domain $[r_0, r_{\text{ring}}]$, \S{}4 Run A center-of-mass period): fundamental radial oscillation period of the finite-width production ring representing the \textbf{macroeconomic medium-term business-cycle period} (typically $T_{\text{cycle}} > T_\Psi > T_{\text{orb}}$ for mass-concentrated ring modes) \\
\end{longtable}
}
\subsection{Independent Variables $(t, r)$, Coupled Fluid and Background Fields, Equation of State, and Euler Equations}
Because this section bridges fluid mechanics and macroeconomics, we present each building block consistently \textbf{from its physical definition and equation to its economic meaning}.

We begin with the independent variables of \textbf{time $t$ and spatial coordinates}. First, physically, $t$ denotes ordinary \textbf{calendar time (unit: year $[\text{yr}]$)}. Economically, this matches the common annual clock under which borrowing rates $i_{\text{eff}}$ [$\text{yr}^{-1}$], capital-circulation periods, capacity-adjustment timescales $\tau_\eta$, and annual production flows are contracted and measured (rather than transaction-count trading time).

Second, spatial or state coordinates in prior continuum and fluid-economic models fall into four main categories: (i) a \textbf{limit-order price coordinate} centered on the mid-price in single-asset order books \cite{ref29}; (ii) \textbf{individual wealth--income state spaces} applying general mean-field game coupled PDEs \cite{ref30} to link household HJB saving optimization with forward Kolmogorov distribution equations through saving behavior and market-clearing interest rates \cite{ref31}\footnote{Related models derive exponential money distributions \cite{ref32} or propensity-coordinate hyperbolic Euler systems from wealth moments \cite{ref16} (whereas \cite{ref33,ref34} lack spatial continuum advection).}; (iii) a \textbf{continuous space of multiple risk ratings} deriving linearized perturbation waves from financial-quantity-weighted agent motion without a bank-centered attractive potential \cite{ref13}; and (iv) \textbf{money-velocity models} based on incompressible Navier--Stokes equations \cite{ref14} or \textbf{systemic-liquidity models} based on Navier--Stokes equations \cite{ref15} lacking an independent radial risk coordinate. Category (i) addresses single-exchange microstructure, category (ii) tracks distributional dynamics across agents, and categories (iii)--(iv) formulate no central attractive potential anchored at the banking sector.

Here we introduce a radial coordinate $r \in [r_0, \infty)$ bounded below by an inner radius $r = r_0 > 0$ (augmented by azimuthal angle $\phi$ in Section 3 to form polar coordinates). Economically, developing Olkhov's \cite{ref13} idea of a risk-space continuum, $r$ represents \textbf{latent informational-uncertainty and illiquidity risk distance measured outward from the banking sector (central-bank reserves and commercial-bank deposits) at $r = r_0$}\footnote{Unlike geographic borrower--lender distance in empirical banking studies \cite{ref35,ref36}, $r$ here denotes a latent informational and illiquidity risk coordinate.}. Under this minimal 1D coarse-graining, $r \approx r_0$ corresponds to the \textbf{inner banking region} of guaranteed deposits and reserves (a non-producing liquidity pool, abbreviated as ``bank core'' in figures); intermediate $r$ corresponds to the \textbf{real corporate production belt} possessing tangible equipment and steady sales accessible to bank monitoring; and large outer radii ($r \gg r_0$) correspond to \textbf{high-risk asset markets} characterized by high informational opacity and \textbf{short-run physical supply that cannot be expanded quickly even when funds pour in} (such as land or existing equities, where physical quantity is nearly fixed in the short run). Note also how fluid velocity differs from Olkhov \cite{ref13}: Olkhov assigns multiple risk ratings as agent coordinates, treats rating changes as agent motion, and constructs financial-quantity-weighted flow velocities to derive linearized waves. By contrast, CEHD places the banking sector at the inner boundary $r = r_0$ and defines $\boldsymbol{v}$ directly as the \textbf{transport velocity of circulating money itself} moving across risk tiers via lending/reallocation and around firms via commercial settlement even when borrowers' risk ratings remain fixed.

\subsubsection{New Concept (A): Coupling of Fluid Density $\rho$ to Non-Advecting Background Capacity $\eta$, Internal Energy $e$, Temperature $T$, and Sound Speed $c_s$}
\begin{enumerate}
\item \textbf{Continuity equation (fluid density $\rho$ and velocity $\boldsymbol{v}$)}:
In fluid dynamics, a compressible fluid of density $\rho(\boldsymbol{r}, t)$ and velocity $\boldsymbol{v}(\boldsymbol{r}, t)$ with mass sources/sinks $q_\rho(\boldsymbol{r}, t)$ localized near the inner boundary $r \approx r_0$ and mass conservation ($q_\rho = 0$) across the interior ($r > r_0$) obeys
\begin{equation}\label{eq:1}
\frac{\partial \rho}{\partial t} + \nabla \cdot (\rho\boldsymbol{v}) = q_\rho(\boldsymbol{r}, t).
\end{equation}

Economically, $\rho(\boldsymbol{r}, t)$ is \textbf{active money density} per unit economic volume (or disk area) used to settle transactions, and $\boldsymbol{v}$ is money transport velocity. New bank lending (credit creation) and principal repayment or write-offs act as $q_\rho$ near the banking sector $r \approx r_0$, whereas commercial purchases across $r > r_0$ transfer currency directly from buyer to seller, conserving money mass.
\item \textbf{Local saturating relaxation of a non-advecting background field (real supply capacity $\eta$)}:
Physically, we couple the fluid to a non-advecting background state field $\eta(\boldsymbol{r}, t)$ that relaxes locally over timescale $\tau_\eta$ toward a saturating function $\eta_{\text{eq}}(\rho)$ bounded by an upper density $\eta_*(\boldsymbol{r})$:
\begin{equation}\label{eq:2}
\begin{aligned}
   \frac{\partial \eta}{\partial t} &= \frac{\eta_{\text{eq}}(\rho) - \eta}{\tau_\eta}, \\
   \eta_{\text{eq}}(\rho) &= \eta_*(\boldsymbol{r})\frac{\rho}{\rho + \rho_{\text{sat}}}.
   \end{aligned}
\end{equation}

In astrophysical and plasma physics terms, Eq. (2) is mathematically analogous to a \textbf{local non-equilibrium rate equation for an immobile background medium} excited by ambient gas or radiation density $\rho$ up to a finite site or population ceiling $\eta_*(\boldsymbol{r})$ (such as two-level atomic excitation saturation or catalytic surface-reaction relaxation on dust grains). Economically, $\eta(\boldsymbol{r}, t)$ represents \textbf{real goods supply-capacity density}: unlike money, factories and workers cannot advect instantaneously across risk space, expanding utilization linearly with available liquidity during downturns ($\eta_{\text{eq}} \approx (\eta_*/\rho_{\text{sat}})\rho$ for $\rho \ll \rho_{\text{sat}}$) but plateauing at the short-run physical capacity limit $\eta_*(\boldsymbol{r})$ near full employment and plant utilization ($\rho \gg \rho_{\text{sat}}$) with adjustment lag $\tau_\eta$.
\item \textbf{Density ratio $P$ and normalized flux $\boldsymbol{j}_Y$ (price level and real transaction flow)}:
Physically, we define the local density ratio $P(\boldsymbol{r}, t)$ and normalize the mass flux $\boldsymbol{j}_\rho \equiv \rho\boldsymbol{v}$ by $P$ to form the normalized flux $\boldsymbol{j}_Y$:
\begin{equation}\label{eq:3}
P(\boldsymbol{r}, t) \equiv \frac{\rho(\boldsymbol{r}, t)}{\eta(\boldsymbol{r}, t)},
\end{equation}

\begin{equation}\label{eq:4}
\boldsymbol{j}_Y \equiv \frac{\boldsymbol{j}_\rho}{P} = \frac{\rho\boldsymbol{v}}{P} = \eta\boldsymbol{v}.
\end{equation}

Economically, dividing $\rho$ [currency / volume] by $\eta$ [real goods / volume] yields currency per unit real supply: $P(\boldsymbol{r}, t)$ represents the \textbf{local consumer-goods price level} in the intermediate real corporate belt and the \textbf{asset-price level} (e.g. real estate or equities) in large-$r$ high-risk asset markets, while $1/P = \eta/\rho$ measures local real money-balance density. Dividing nominal money flux $\boldsymbol{j}_\rho$ by price $P$ converts monetary units into physical goods units, so $\boldsymbol{j}_Y = \eta\boldsymbol{v}$ is \textbf{real transaction flux}, and its integral across a reference cross-section $S_{\text{real}}$ of the corporate sector, $\Phi_Y(t) \equiv \int_{S_{\text{real}}} \boldsymbol{j}_Y \cdot d\boldsymbol{S}$ [unit: real goods $\text{yr}^{-1}$], defines an annual \textbf{real transaction activity index} (proportional to real GDP, $Y(t) \propto \Phi_Y(t)$, when the value-added share of gross transactions is stable\footnote{National-accounts \textbf{GDP} measures value added whereas transactions-based exchange equations cover gross transactions; linking local $\rho\boldsymbol{v} = P\eta\boldsymbol{v}$ to aggregate $MV = PY$ requires value-added weights and aggregate indices.}). By Eq. (4), once flow speed $|\boldsymbol{v}|$ reaches an upper bound (such as the sonic choking limit derived in Section 2.2) and supply capacity saturates at $\eta \to \eta_*$, further compression of $\rho$ raises $P = \rho/\eta_*$ without increasing $\Phi_Y$. Because $P(\boldsymbol{r}, t)$ depends on $r$, asset prices at large $r$ can surge while everyday goods prices at intermediate $r$ remain stable.
\item \textbf{Internal energy $e$, temperature $T$, pressure $p$, and sound speed $c_s$ (equation of state and finite price-adjustment speed)}:
In kinetic gas theory, microscopic random motion of particles around the macroscopic mean velocity $\boldsymbol{v}$ defines \textbf{specific internal energy} $e$ per unit mass (and \textbf{internal energy density} $\rho e$ per unit volume). Under an ideal-gas equation of state with effective adiabatic index $\gamma > 1$, \textbf{temperature} $T \equiv (\gamma - 1)e$ is simply the intensive re-expression of specific internal energy $e$, while momentum transport by random motion produces isotropic \textbf{pressure} $p = (\gamma - 1)\rho e = \rho T$. Small pressure disturbances propagate at the \textbf{adiabatic sound speed} $c_s$ (reducing to isothermal sound speed $c_T \equiv \sqrt{T}$ in isothermal processes $\gamma \to 1$), defining the \textbf{Mach number} $\mathcal{M}$:
\begin{equation}\label{eq:5}
\begin{aligned}
   T &\equiv (\gamma - 1)e, \\
   p &= (\gamma - 1)\rho e = \rho T, \\
   c_s &\equiv \sqrt{\left(\frac{\partial p}{\partial \rho}\right)_s} = \sqrt{\gamma T}, \\
   \mathcal{M} &\equiv \frac{|\boldsymbol{v}|}{c_s}.
   \end{aligned}
\end{equation}

Economically, internal energy corresponds to the intensity of microscopic dispersion whereby individual units of money do not move in lockstep at mean velocity $\boldsymbol{v}$, but scatter across diverse projects and arbitrage trades (if all participants freeze into uniform safe hoarding, random dispersion vanishes and $e \to 0$). Thus, the extensive density \textbf{$\rho e$ measures the market's total risk-bearing capacity (balance-sheet credit buffer)} absorbing uncertainty, whereas its intensive per-unit-money counterpart \textbf{$T = (\gamma - 1)e$ measures market risk tolerance}---how actively individual funds diversify and reallocate across risky opportunities---and \textbf{$p = \rho T$ represents portfolio-diversification pressure} pushing funds out of overcrowded markets (whereas \textit{portfolio diversification} is standard in economics and finance, \textit{portfolio-diversification pressure} is our model terminology translating that diversification motive into mechanical fluid pressure).

The economic meaning of a \textbf{finite sound speed $c_s = \sqrt{\gamma T}$} merits explicit comparison with standard theory. Here $c_s$ is not the communication speed of news or price quotes (which travel nearly instantaneously over networks), but the \textbf{propagation speed of capital-backed arbitrage and price adjustment}, whereby actual money $\rho$ moves across markets to eliminate price and supply--demand imbalances. Frictionless Walrasian equilibrium models idealize arbitrage as instantaneous ($c_s \to \infty$, the incompressible limit), while standard one-zone DSGE models \cite{ref03,ref04} incorporate temporal frictions such as price/wage stickiness and investment adjustment costs without specifying a spatial propagation speed across risk tiers. In modern finance, however, even when information arrives instantly, real cross-market arbitrage requires dedicated capital and margin \cite{ref27}, and over-the-counter counterparty search, intermediary capital-raising delays, and infrequent portfolio adjustments can slow capital movement across markets \cite{ref28}---mechanisms established under \textbf{``limits of arbitrage'' \cite{ref27} and ``slow-moving capital'' \cite{ref28}}.

Motivated by these capital-mobility frictions, CEHD models the finite propagation speed of capital-backed price adjustment as a hydrodynamic sound speed $c_s$. Because $(1/\rho)\nabla p$ has dimensions $[v^2]$, $c_s^2 = \gamma(\gamma - 1)e = \gamma T$ captures the fact that markets with deeper risk-bearing buffers $e$ (higher risk tolerance $T$) arbitrage imbalances faster; consequently, $\mathcal{M}^2 = |\boldsymbol{v}|^2/c_s^2 \propto (\frac{1}{2}\rho|\boldsymbol{v}|^2)/(\rho e)$ measures directed capital-rush energy relative to risk-bearing buffer, and when crisis-induced buffer depletion drives $e, T \to 0$ and $c_s \to 0$\footnote{Funding and margin liquidity spirals \cite{ref37} are hypothesized in CEHD to deplete risk-bearing buffer $e$ (lowering $T$ and $c_s$).}, even moderate capital flows outrun price adjustment and become supersonic ($\mathcal{M} > 1$) (qualitative results below hold for any monotonic equation of state with $\partial c_s^2/\partial T > 0$ and $c_s \to 0$ as $T \to 0$).
\end{enumerate}
\subsubsection{New Concept (B): Euler Equations in an Attractive Central Potential $\Phi(\boldsymbol{r}; i_{\text{eff}})$, Hydrostatic Balance, and Bernoulli's Theorem}
Physically, a compressible fluid moving in an external potential $\Phi(\boldsymbol{r}; i_{\text{eff}})$ obeys the Euler momentum and total-energy conservation equations:

\begin{equation}\label{eq:6}
\begin{aligned}
\frac{\partial \boldsymbol{v}}{\partial t} + (\boldsymbol{v}\cdot\nabla)\boldsymbol{v} &= -\frac{1}{\rho}\nabla p - \nabla\Phi(\boldsymbol{r}; i_{\text{eff}}), \\
\frac{\partial E}{\partial t} + \nabla\cdot\bigl[(E + p)\boldsymbol{v}\bigr] &= -\rho\boldsymbol{v}\cdot\nabla\Phi + \dot{Q},
\end{aligned}
\end{equation}
where $E = \rho e + \frac{1}{2}\rho|\boldsymbol{v}|^2$ and $\dot{Q}$ is net non-adiabatic heat exchange. Economically, borrowers operating at risk distance $r$ must remit periodic interest and principal payments back to the banking sector at $r_0$ at the effective private borrowing rate $i_{\text{eff}}$\footnote{The \textbf{effective borrowing rate} $i_{\text{eff}}$ combines a reference risk-free rate with a borrower \textbf{credit spread} (plus term-premium components relative to short-term policy rates).}; this inward debt-service pull increases with $i_{\text{eff}}$ and corresponds to the inward restoring acceleration $-\nabla\Phi(\boldsymbol{r}; i_{\text{eff}})$. In the energy equation (second line of Eq. (6)), $-\rho\boldsymbol{v}\cdot\nabla\Phi$ represents work done against or by this debt-service pull during radial capital shifts, while $\dot{Q}$ represents \textbf{net external injection minus dissipation of balance-sheet risk-bearing capacity ($\rho e$)}: positive $\dot{Q} > 0$ (``heating'') corresponds to buffer replenishment and rising risk appetite from retained operating profits, fiscal transfers, or credit support, whereas negative $\dot{Q} < 0$ (``cooling'') corresponds to buffer erosion from loan defaults, collateral write-downs, or margin-call deleveraging (modeled as thermal relaxation over $\tau_{\text{th}}$ in Section 4 / Appendix A and extended to nonlinear heating--cooling in Section 5.3).

Because physical conservation laws play a central role in CEHD, it is important to clarify what economic symmetries or timescale separations justify treating $\rho$, $E$, and the commercial circulation intensity $\ell$ (introduced in Section 3) as conserved up to explicit source terms. First, \textbf{money mass conservation} (Eq. (1) for $r > r_0$, $q_\rho = 0$) is an \textbf{exact accounting identity}: settling any market purchase transfers currency one-for-one from buyer to seller without creating or destroying money outside bank credit creation and repayment near $r_0$. By contrast, \textbf{total energy $E$} (Eq. (6)) and \textbf{commercial circulation intensity $\ell = r v_\phi$} (specific angular momentum, Section 3.1 Eq. (12)) are \textbf{not} permanent accounting invariants over arbitrarily long horizons, because profits, write-offs, and structural reorganization alter them over multi-quarter timescales ($\tau_{\text{th}}$, $1/\nu_\ell$ in Appendix A Eq. (A1)). On \textbf{short-to-medium reallocation and crisis timescales ($t \ll \tau_{\text{th}}$)}, however, capital shifts across markets much faster than aggregate balance sheets are rebuilt or written off ($\dot{Q} \approx 0$, the adiabatic regime). Local conservation of $E = \rho e + \frac{1}{2}\rho|\boldsymbol{v}|^2$ then expresses the direct conversion between \textbf{balance-sheet buffers / crowding pressure ($\rho e + p$)} and \textbf{directional capital-flow intensity ($\frac{1}{2}\rho|\boldsymbol{v}|^2$)}: during booms, abundant buffers and low-yield crowding propel outward capital flows (Eq. (8)), whereas when an inward panic rush hits a settlement bottleneck at a shock front ($\boldsymbol{v} \downarrow$), the halted rush of urgent refinancing and liquidation demand cannot vanish instantaneously and instead converts directly into acute funding congestion ($\rho e$ and $p$ jump simultaneously; Section 2.2). Likewise, because radial debt service to banks acts orthogonally to inter-firm payments around the supply chain $\phi$ and multi-quarter procurement and trade-credit contracts lock in ongoing business commitments, $\ell = r v_\phi$ is approximately conserved across short-run radial shifts ($D\ell/Dt \approx 0$; Section 3.1).

In a static, non-rotating state ($\boldsymbol{v} = \boldsymbol{0}$), the momentum equation reduces to \textbf{hydrostatic equilibrium} (yielding an exponential Boltzmann density profile in the isothermal case $T = \text{const}$),

\begin{equation}\label{eq:7}
\begin{aligned}
\frac{1}{\rho}\frac{dp}{dr} + \frac{d\Phi}{dr} &= 0, \\
\rho(r) &= \rho(r_0)\exp\!\left[-\frac{\Phi(r) - \Phi(r_0)}{T}\right],
\end{aligned}
\end{equation}
which economically expresses the balance between outward portfolio-diversification pressure and inward debt-service pull toward the banking sector. Along a steady adiabatic streamline ($\dot{Q}=0$, barotropic relation $dh = dp/\rho$), specific energy conservation gives \textbf{Bernoulli's theorem}:

\begin{equation}\label{eq:8}
\begin{aligned}
B &\equiv \frac{1}{2}|\boldsymbol{v}|^2 + h + \Phi = \text{const}, \\
h &\equiv e + \frac{p}{\rho} = \frac{\gamma}{\gamma - 1}T.
\end{aligned}
\end{equation}
Physically, at constant $B$, kinetic energy varies as $\Delta(\frac{1}{2}|\boldsymbol{v}|^2) = -\Delta h - \Delta\Phi$: higher upstream stagnation enthalpy $h_0$ near the center (raising $B = h_0 + \Phi(r_0)$) yields a larger enthalpy drop $-\Delta h = h_0 - h(r) > 0$ (pressure-expansion work) capable of overcoming the potential barrier $\Delta\Phi = \Phi(r) - \Phi(r_0) > 0$ to accelerate outward flow. Economically, this means that stronger market overheating and investment driving potential (specific enthalpy $h$) offset the inward restraint of nominal borrowing rates and accelerate capital outflow into riskier markets\footnote{A qualitative analogy with the macroeconomic \textbf{Fisher relation} (though $T = (\gamma - 1)e$ measures microscopic dispersion energy rather than mean expected inflation).}.

\subsection{Physics of Transonic Flow: Acoustic Choking, Acoustic Horizon, and Accretion Shocks}
For steady, inviscid barotropic flow ($dh = dp/\rho$, local sound speed $c_s^2 = dp/d\rho$) in a channel whose cross-sectional area scales as $A(r) \propto r^\nu$ (\textbf{spatial geometric index} $\nu = 0$: constant-area 1D duct; $\nu = 1$: 2D disk with circumference $2\pi r \propto r^1$; $\nu = 2$: 3D sphere with surface area $4\pi r^2 \propto r^2$), combining $\dot{M} = A(r)\rho |v_r| = \text{const}$ with Eq. (6) generalizes the spherical Parker \cite{ref25} and Bondi \cite{ref26} problems to arbitrary geometric index $\nu$ in terms of the radial Mach number $\mathcal{M}_r \equiv |v_r|/c_s$:

\begin{equation}\label{eq:9}
\left(\mathcal{M}_r^2 - 1\right)\frac{d\ln|v_r|}{dr} = \frac{\nu}{r} - \frac{1}{c_s^2}\frac{d\Phi}{dr}.
\end{equation}
Physically, the right-hand side of Eq. (9) expresses the competition between geometric cross-sectional expansion ($\nu/r > 0$) and the inward restoring pull of the central potential ($-\frac{1}{c_s^2}\frac{d\Phi}{dr} < 0$), while the left-hand factor $(\mathcal{M}_r^2 - 1)$ reverses both the velocity-gradient response and the causal propagation of acoustic disturbances across the \textbf{sonic critical point ($\mathcal{M}_r = 1$)}. In \textbf{subsonic flow ($\mathcal{M}_r < 1$)}, flow speed $|v_r|$ is slower than sound speed $c_s$, so pressure disturbances generated downstream propagate upstream at net speed $c_s - |v_r| > 0$, allowing the entire stream to adjust smoothly in upstream--downstream pressure balance. In \textbf{supersonic flow ($\mathcal{M}_r > 1$)}, by contrast, flow speed exceeds $c_s$ and sweeps acoustic waves downstream so that no pressure signal can travel upstream across the sonic surface $\mathcal{M}_r = 1$ (\textbf{an acoustic horizon}); unable to sense downstream high-pressure regions in advance, a supersonic stream reconnecting to a subsonic downstream state generally decelerates discontinuously across a shock wave.

Economically, \textbf{subsonic flow ($\mathcal{M}_r < 1$)} corresponds to \textbf{normal, arbitrage-regulated markets}: because cross-market capital reallocation $|v_r|$ is slower than the propagation speed $c_s$ of arbitrage and price adjustment, price increases, yield compression, or funding congestion in destination (downstream) markets propagate back upstream ($c_s - |v_r| > 0$) via counter-arbitrage and smoothly restrain further inflows. \textbf{Supersonic flow ($\mathcal{M}_r > 1$)} corresponds to \textbf{runaway speculative rushes or panic flights that outrun price adjustment}---arising either when strong overheating accelerates outward flows or when crisis-induced buffer depletion collapses sound speed $c_s \to 0$. Once capital flow crosses the economic acoustic horizon ($\mathcal{M}_r = 1$), abrupt price swings or liquidity bottlenecks in the destination market cannot propagate upstream fast enough to brake incoming funds, producing one-way stampedes (speculative bubble outflows or bank-run-like flights to safety) unchecked by price feedback.

\subsubsection{(1) Real-Activity Saturation and Inflation via Choking Plus Capacity Ceiling (Physical Interpretation of Phenomenon 3)}
\begin{itemize}
\item \textbf{Physical mechanism}: Under fixed upstream thermodynamic conditions and channel geometry, a flow can connect smoothly from upstream to downstream without singularity only if the right-hand side of Eq. (9) vanishes simultaneously wherever the flow reaches $\mathcal{M}_r = 1$ on the left-hand side---that is, at the \textbf{critical sonic throat} ($r = r_c$: $\frac{\nu}{r_c} = \frac{1}{c_s^2}\frac{d\Phi}{dr}\big|_{r_c}$). The transonic critical curve passing smoothly through $\mathcal{M}_r = 1$ at $r = r_c$ sets the maximum steady mass flux $\dot{M}_{\max}$. Attempting to force a larger steady flux ($\dot{M} > \dot{M}_{\max}$) causes the flow to reach $\mathcal{M}_r = 1$ upstream of $r_c$ where the right-hand side of Eq. (9) is non-zero; the velocity gradient $|dv_r/dr|$ then diverges to infinity and the integral curve folds back upstream in the $(r, |v_r|)$ phase plane, becoming double-valued at the same radius $r$ and failing to reach $r_c$. Consequently, no single-valued steady velocity profile $v_r(r)$ extending globally from upstream to downstream exists for $\dot{M} > \dot{M}_{\max}$---the classic \textbf{acoustic choking} of a de Laval nozzle or Bondi flow.
\item \textbf{Economic interpretation}: Because $(\rho, \boldsymbol{v}, E)$ in Eqs. (1)--(6) evolve without back-reaction from $\eta$, sonic choking ($\mathcal{M}_r = 1$), supply saturation ($\eta \to \eta_*$), and real-flux saturation are distinct conditions that act jointly: once throat speed chokes at $|v_r(r_c)| = c_s(r_c)$ for given upstream temperature and separately imposed real capacity Eq. (2) saturates at $\eta \to \eta_*(r_c)$, real throat throughput is bounded by $\dot{Y}_{\max} = A(r_c)\eta_*(r_c)c_s(r_c)$, so further upstream increases in $\rho$ translate into price increases $P = \rho/\eta_*$.
\end{itemize}
\subsubsection{(2) Abrupt Capital Retreat and Funding-Pressure Jumps via Transonic Accretion Shocks (Physical Interpretation of Phenomenon 4)}
\begin{itemize}
\item \textbf{Physical mechanism}: Under $v_r \to -v_r$ symmetry, Eq. (9) admits inward accretion solutions accelerating across a sonic point into \textbf{supersonic infall ($\mathcal{M}_1 > 1$)}. Shock formation does not require a rigid wall: when downstream boundary conditions and the entropy condition are satisfied, supersonic flow can jump discontinuously to a subsonic branch ($\mathcal{M}_2 < 1$) via a standing or propagating shock---as in galactic spiral shocks in two-phase \cite{ref38} or isothermal \cite{ref39} disks and standing shocks in rotating accretion flows \cite{ref22,ref23}, including wall-free black-hole solutions \cite{ref23}. Across a mass-conserving adiabatic normal shock with flow speeds $w_i \equiv |v_{r,i} - V_{\text{sh}}|$ relative to shock speed $V_{\text{sh}}$ and upstream relative Mach number $\mathcal{M}_1 \equiv w_1/c_{s1} > 1$, the \textbf{Rankine--Hugoniot (RH) relations} hold:
\begin{equation}\label{eq:10}
\begin{aligned}
  \chi \equiv \frac{\rho_2}{\rho_1} = \frac{w_1}{w_2} &= \frac{(\gamma+1)\mathcal{M}_1^2}{(\gamma-1)\mathcal{M}_1^2 + 2}, \\
  \frac{p_2}{p_1} &= \frac{2\gamma\mathcal{M}_1^2 - (\gamma-1)}{\gamma+1}.
  \end{aligned}
\end{equation}
\item \textbf{Economic interpretation and inverse Hugoniot relation}: Across an inward crisis shock, relative flow speed drops to $1/\chi$ of its upstream value ($\rho_2 = \chi\rho_1$) while static pressure jumps by $p_2/p_1$. Eliminating $\mathcal{M}_1^2$ from Eq. (10) yields the exact \textbf{inverse Hugoniot relation} for the effective adiabatic index $\gamma_{\text{eff}}$:
\begin{equation}\label{eq:11}
\gamma_{\text{eff}} = \frac{(\chi + 1)(p_2/p_1 - 1)}{(\chi - 1)(p_2/p_1 + 1)}.
\end{equation}
\end{itemize}
In strong shocks ($\mathcal{M}_1 \gg 1$), adiabatic shocks ($\gamma_{\text{eff}} = 5/3$, where nominal balances and energy remain trapped in the flow) cap density compression at a Mach-independent constant ceiling $\chi_{\max} = (\gamma_{\text{eff}}+1)/(\gamma_{\text{eff}}-1) = 4$ (with downstream relative Mach number bounded below by $1/\sqrt{5} \approx 0.447$) while converting kinetic energy into a large pressure jump $p_2/p_1 \propto \mathcal{M}_1^2$. In the isothermal limit ($\gamma_{\text{eff}} \to 1$, where shock-generated heat is immediately dissipated or radiated out of the system), no such constant ceiling exists and density compression itself grows quadratically with Mach number as $\chi = \rho_2/\rho_1 = \mathcal{M}_1^2$ by Eq. (10)\footnote{Weak jumps ($\chi \to 1$) amplify measurement error through the denominator $(\chi - 1)$ of Eq. (11), and incorporating in-shock debt write-offs as a mass sink ($q_\rho < 0$) would modify the mass-flux continuity relation $\rho_1 w_1 = \rho_2 w_2$.}.

\subsubsection{(3) What 1D/Spherical Models Capture and Three Economic Phenomena They Cannot Explain}
To summarize our results thus far, even a non-rotating 1D or spherically symmetric model with purely radial lending and repayment flows $v_r$ (Eqs. (1)--(11)) already captures several key macroeconomic mechanisms once finite arbitrage propagation speed (sound speed $c_s$) and a short-run supply ceiling are introduced: (i) the distinction between normal price-feedback-regulated markets (subsonic flow) and one-way runaway rushes or panic flights that outrun price adjustment (supersonic flow); (ii) the saturation of real transaction output and conversion of excess liquidity injection into price inflation when sonic flow choking coincides with physical capacity saturation (Phenomenon 3); and (iii) liquidity crises in which rapid flight to safety decelerates discontinuously across an accretion shock, simultaneously depressing money turnover and spiking short-term funding pressure (Phenomenon 4).

Nevertheless, purely radial, non-rotating models (Eqs. (7) and (9)) still cannot account for three core economic phenomena:

\begin{enumerate}
\item \textbf{Sustained retention of working capital in the productive corporate sector during calm, stable periods}:
Physically, in non-rotating hydrostatic equilibrium (Eq. (7), $\rho(r) = \rho(r_0)\exp[-(\Phi(r)-\Phi(r_0))/T]$), only thermal pressure supports the fluid against the inward potential pull $g \equiv d\Phi/dr > 0$. Because the characteristic spatial thickness over which density falls by $1/e$---the \textbf{pressure (atmospheric) scale height} $H_p \equiv T/g$---is proportional to temperature $T$, low temperature ($T \ll \Delta\Phi$) shrinks $H_p$ and collapses the fluid onto the inner boundary $r_0$. Economically, this would imply that the calmer and less speculative an economy is (low risk tolerance $T$), the more its funding distribution $H_p$ shrinks out of corporate production back into bank deposits at $r_0$---failing to explain how vast working capital remains deployed in productive firms while paying interest during stable times.
\item \textbf{Medium-term business cycles of several to ten years exceeding single-turnover capital recovery periods (Phenomenon 1)}:
Physically, a monotonically increasing central potential $\Phi(r)$ ($d\Phi/dr > 0$) has no off-center stable potential minimum around which fluid parcels can execute autonomous radial oscillations. Economically, it therefore cannot generate endogenous medium-term expansions and contractions of corporate activity whose period exceeds the few-year single-turnover recovery time of productive capital.
\item \textbf{High-risk asset bubbles triggered via two distinct pathways---prolonged low interest rates or overheating real booms (Phenomenon 2)}:
Physically, a non-rotating monotonic potential with thermal pressure has no local potential barrier separating intermediate radii from outer radii, producing only smooth thermal expansion as $T$ rises. Economically, it cannot explain why funds normally retained within productive industry abruptly spill over into outer real-estate or equity markets once either borrowing rates fall below a threshold or an overheating real-sector boom surges even at normal interest rates.
\end{enumerate}
All three omissions stem from the fact that the purely radial model represents only linear lending and repayment with the banking sector, omitting the \textbf{closed commercial circulation} through which productive firms repeatedly purchase inputs, manufacture, sell, and collect revenue to generate value added and profit in every period. Accounting for these phenomena therefore requires adding a new dynamical degree of freedom to the physical model corresponding to closed-loop commercial circulation. In Section 3, we introduce this degree of freedom as azimuthal rotation orthogonal to radial lending flows, extending the model to an axisymmetric rotating economic disk.

\section{New Physical Concepts (II): Axisymmetric Rotating Economic Disk and the Centrifugal Barrier of Commercial Circulation}
\subsection{Separation of Radial Lending Flow and Azimuthal Commercial Circulation, Inverse-Distance Borrowing Potential, and Transonic Phase Portrait (Figure 1)}
Productive firms do not deploy borrowed funds into random thermal motion ($T$); rather, they continuously circulate capital around a \textbf{closed commercial loop} (``input purchase $\to$ manufacturing $\to$ sales $\to$ consumption $\to$ revenue collection'') to generate value added and service debt. In astrophysics, cold gas carrying angular momentum forms rotationally supported disks---exhibiting inner Roche cusps in thick-disk equilibria \cite{ref20} and multiple sonic critical points in rotating transonic flows \cite{ref21,ref22,ref23} (see \cite{ref24} for local saddle-type X-point and center-type O-point classification in the inviscid limit). Empirically, network studies applying the Helmholtz--Hodge decomposition to supplier--customer links \cite{ref40}, inter-firm bank transfers \cite{ref41}, and international value-added flows \cite{ref42} show that economic flows likewise decompose into potential-gradient and divergence-free circular components, motivating our distinction between radial and azimuthal motion\footnote{Decomposition of transaction, payment, and value-added networks into gradient and circular flows \cite{ref40,ref41,ref42} motivates separating radial and azimuthal motion; short-run conservation of $\ell$ is our own model assumption.}.

We therefore formulate a \textbf{2D axisymmetric rotating economic disk} in polar coordinates $(r, \phi)$ (\textbf{New Concept C}; because the circumferential flow cross-section grows linearly with radius as $A(r) = 2\pi r \propto r^1$, the spatial geometric index in Eq. (9) is \textbf{$\nu = 1$}, and active money density $\rho(r, t)$ and real supply-capacity density $\eta(r, t)$ in Table 1 are measured per unit disk area). Decomposing velocity into orthogonal components $(v_r, v_\phi)$, we define $\ell$ as the product of radius $r$ and azimuthal speed $v_\phi$:

\begin{equation}\label{eq:12}
\ell \equiv r v_\phi.
\end{equation}
\begin{enumerate}
\item \textbf{Radial velocity $v_r$ (lending and repayment flow with the banking sector)}: Credit expansion and risk-asset outflow outward from the banking sector at $r_0$ ($v_r > 0$), and principal/interest repayment or capital retrenchment inward ($v_r < 0$).
\item \textbf{Azimuthal velocity $v_\phi(r)$ and $\ell$ in Eq. (12) (inter-firm commercial circulation and turnover intensity)}: Physically, $\ell$ in Eq. (12) is the \textbf{specific angular momentum} per unit mass of a fluid element, conserved along radial displacements ($D\ell/Dt = 0$) in an axisymmetric field ($\partial/\partial\phi = 0$) free of azimuthal frictional torques. Economically, whereas $v_\phi$ is the speed of closed-loop commercial settlement within risk tier $r$, $\ell = r v_\phi$ represents \textbf{commercial circulation intensity per unit money (turnover momentum weighted by risk distance $r$)}. Because real inter-firm supply chains operate under multi-quarter procurement contracts, production schedules, distribution networks, and trade-credit settlement terms, established commercial turnover momentum $\ell$ does not vanish or adjust instantaneously when changing financial conditions shift funds radially in $r$ over the short run (shifting outward to higher-$r$ projects with longer capital-recovery cycles slows circuit speed $v_\phi = \ell/r$, whereas retreating inward to lower-$r$ core operations requires faster short-cycle settlement turnover $v_\phi = \ell/r$ to honor existing contractual commitments). We idealize this contractual persistence of supply-chain turnover across short-run shifts in risk position $r$ as approximate conservation of specific angular momentum ($D\ell/Dt \approx 0$). Although we adopt the inviscid (Euler) limit here to isolate minimal transonic transitions and shock waves, modeling longer-term inter-sector coupling naturally calls for introducing an \textbf{effective viscosity}---analogous to turbulent viscosity in astrophysical accretion disks \cite{ref24}---representing adjustment frictions and cross-tier trade-credit or supply-chain coupling. Whereas prior non-rotating Navier--Stokes economic models \cite{ref14,ref15} treated viscosity as translational drag parameterized by output volatility or market friction, effective viscosity in a differentially rotating CEHD disk redistributes commercial angular momentum $\ell$ outward across risk tiers while driving steady capital return toward the banking sector (in Section 4, we use only a minimal local relaxation term toward target turnover [Appendix A, Eq. (A1)]).
\end{enumerate}
Physically, in an inertial frame it is the inward central attraction (introduced below) that acts as the \textbf{centripetal force} bending tangentially moving fluid into a closed circular orbit; projected onto the 1D radial momentum equation, conservation of specific angular momentum $\ell = r v_\phi$ manifests as an apparent outward inertial force---the \textbf{centrifugal acceleration (centrifugal barrier)} $+\ell^2/r^3$---which takes a finite maximum $+\ell^2/r_0^3$ at $r = r_0$ (preventing collapse into the center) and decays rapidly as $r^{-3}$ at large radii (distinct from active outward thermal pressure $-\frac{1}{\rho}\partial_r p$). Economically, corporate working capital is not sitting at rest, but continuously moving from buyer to seller along ongoing supply-chain loops ($v_\phi \neq 0$): periodic interest and principal payments to banks provide the inward centripetal pull confining this tangential settlement stream to a closed circulation ring, while $+\ell^2/r^3$ represents the \textbf{inertial barrier of ongoing contractual business commitments} resisting abrupt withdrawal of working capital into idle bank deposits at $r_0$. Compressing funds toward $r_0$ at fixed $\ell$ requires rapid turnover $v_\phi = \ell/r$ that sharply intensifies this working-capital retention barrier, whereas at large $r$ the barrier fades as $r^{-3}$ and inward debt-service pull ($\propto r^{-2}$) dominates---determining an interior equilibrium ring $r_{\text{eq}}$ through geometric force balance rather than neoclassical diminishing marginal productivity\footnote{In neoclassical growth theory (including the Inada endpoint conditions \cite{ref43}), continuous strictly decreasing marginal productivity approaching $+\infty$ at $0$ and $0$ at $\infty$ ensures an interior equilibrium for any positive interest rate, whereas our finite inner radius $r_0 > 0$ requires $\ell^2/(\alpha i_{\text{eff}}) \ge r_0$ for $r_{\text{eq}} \ge r_0$.}.

Next, in this section we introduce no additional spatial length-scale parameters and adopt the simplest \textbf{inverse-distance central attractive potential}:

\begin{equation}\label{eq:13}
\Phi(r; i_{\text{eff}}) = -\frac{\alpha i_{\text{eff}}}{r}.
\end{equation}
Physically, Eq. (13) is a Newtonian or Coulomb central potential whose negative gradient $-\partial\Phi/\partial r = -\alpha i_{\text{eff}}/r^2 < 0$ exerts an inward inverse-square restoring acceleration toward the center. Economically, Eq. (13) represents the minimal hypothesis that debt-service payments proportional to the effective borrowing rate $i_{\text{eff}}$ pull funds back toward the banking sector ($r_0$), with direct restoring acceleration weakening with risk distance $r$.

Combining rotation Eq. (12) with the inverse-distance potential Eq. (13) defines two distinct potentials plotted in the top panels of Figure 1:

\begin{equation}\label{eq:14}
\begin{aligned}
\Phi_{\text{eff}}(r) &\equiv -\frac{\alpha i_{\text{eff}}}{r} + \frac{\ell^2}{2r^2}, \\
\Psi(r) &\equiv \Phi_{\text{eff}}(r) - c_T^2\ln\!\left(\frac{r}{r_0}\right).
\end{aligned}
\end{equation}
Both the dashed curve \textbf{$\Phi_{\text{eff}}(r)$ (mechanical effective potential)} and the solid curve \textbf{$\Psi(r)$ (steady isothermal flow potential incorporating the $2\pi r$ cross-sectional widening)} admit exact closed-form extrema and a critical threshold, highlighting their distinct roles:

\begin{equation}\label{eq:15}
\begin{aligned}
r_{\text{eq}} &= \frac{\ell^2}{\alpha i_{\text{eff}}}, \\
r_{O,X} &= \frac{\alpha i_{\text{eff}} \mp \sqrt{(\alpha i_{\text{eff}})^2 - 4 c_T^2 \ell^2}}{2 c_T^2}, \\
i_{\text{eff,OX}} &\equiv \frac{2\,c_T\,\ell}{\alpha}.
\end{aligned}
\end{equation}
\begin{itemize}
\item \textbf{Dashed curve $\Phi_{\text{eff}}(r)$ (hydrostatic $v_r = 0$ active-money-density peak $r_{\text{eq}}$ and finite-depth well)}: Governs the radial Euler equation $\frac{\partial v_r}{\partial t} + v_r\frac{\partial v_r}{\partial r} = -\frac{1}{\rho}\frac{\partial p}{\partial r} - \frac{d\Phi_{\text{eff}}}{dr}$, combining inward interest-rate pull ($-\alpha i_{\text{eff}}/r^2$) and outward centrifugal support ($+\ell^2/r^3$). In hydrostatic balance ($v_r = 0$, isothermal $p = c_T^2\rho$), pressure balance reads $c_T^2\frac{d\ln\rho}{dr} = -\frac{d\Phi_{\text{eff}}}{dr}$, so \textbf{hydrostatic active money density $\rho(r) \propto \exp[-\Phi_{\text{eff}}(r)/c_T^2]$ always peaks at the minimum $r = r_{\text{eq}}$ of $\Phi_{\text{eff}}(r)$} (first relation in Eq. (15)). Under Eq. (13), $\Phi_{\text{eff}}(r)$ has no outer local maximum (rising monotonically toward $\Phi_{\text{eff}}(r) \to 0$ as $r \to \infty$), \textbf{yet its potential well depth $\Delta\Phi_{\text{well}} \equiv \Phi_{\text{eff}}(\infty) - \Phi_{\text{eff}}(r_{\text{eq}}) = (\alpha i_{\text{eff}})^2/(2\ell^2)$ is finite and becomes quadratically shallower ($\propto i_{\text{eff}}^2/\ell^2$) as $i_{\text{eff}}$ is lowered or $\ell$ rises} (compare Figure 1a and Figure 1b).
\item \textbf{Solid curve $\Psi(r)$ (sonic critical points $r_O, r_X$ of steady flow $v_r \neq 0$ and critical rate $i_{\text{eff,OX}}$)}: In steady radial flow ($v_r \neq 0$) at isothermal sound speed $c_T = \sqrt{T_0}$, \textbf{the widening circumferential cross-section $A(r) = 2\pi r$} in the polar continuity equation $\dot{M} = 2\pi r\,\rho\,|v_r| = \text{const}$ adds the geometric nozzle term $\frac{d\ln\rho}{dr} = -\frac{1}{r} - \frac{d\ln|v_r|}{dr}$ (identical to a de Laval nozzle or Parker's solar wind \cite{ref25}). Consequently, Eq. (9) becomes $(\mathcal{M}_r^2 - 1)d\ln|v_r|/dr = \frac{1}{r} - \frac{1}{c_T^2}\frac{d\Phi_{\text{eff}}}{dr} = -\frac{1}{c_T^2}\frac{d\Psi}{dr}$, governed by a three-term balance:
\[
-\frac{d\Psi}{dr} = +\frac{\ell^2}{r^3} - \frac{\alpha i_{\text{eff}}}{r^2} + \frac{c_T^2}{r}.
\]
\end{itemize}
Here $+c_T^2/r$ is the cross-sectional expansion term from $-c_T^2\ln(r/r_0)$, decaying more slowly at large $r$ than inverse-square attraction ($\propto r^{-2}$). Because $+r^{-3}$ dominates at small $r$ and $+r^{-1}$ dominates at large $r$, \textbf{whether an inward-pulling intermediate confining zone ($-d\Psi/dr < 0$, i.e., an upward slope on solid $\Psi(r)$) exists} depends on whether $\Delta\Phi_{\text{well}} > 2 c_T^2$---equivalently, whether the discriminant $(\alpha i_{\text{eff}})^2 - 4 c_T^2 \ell^2$ of $d\Psi/dr = 0 \Longleftrightarrow c_T^2 r^2 - \alpha i_{\text{eff}}\,r + \ell^2 = 0$ is positive---defining the \textbf{critical sonic-barrier borrowing rate $i_{\text{eff,OX}} \equiv 2 c_T \ell / \alpha$} ($\Delta\Phi_{\text{well}}/c_T^2 = 2$) in Eq. (15).

Thus, from the minimal inverse-distance potential Eq. (13) and rotation Eq. (12) alone, \textbf{the competition between the finite-depth rotational-interest well $\Delta\Phi_{\text{well}}$ and 2D thermal dispersion expansion $c_T^2$} divides the disk across $i_{\text{eff}} = i_{\text{eff,OX}}$ into the \textbf{two qualitatively distinct economic regimes} and \textbf{transonic phase portraits $(r, |v_r|/c_T)$} shown in Figure 1 (contoured by the normalized steady isothermal Bernoulli invariant $H \equiv \frac{1}{2}(\mathcal{M}_r^2 - 1) - \ln\mathcal{M}_r + [\Psi(r) - \Psi_{\text{ref}}]/c_T^2$):

\begin{enumerate}
\item \textbf{Normal confined regime (Figure 1a, $i_{\text{eff}} > i_{\text{eff,OX}}$, i.e., deep well $\Delta\Phi_{\text{well}} > 2 c_T^2$)}:
\begin{itemize}
\item \textbf{Physical phase-space structure ($r_O$, $r_X$, and four contour domains)}: Whenever $i_{\text{eff}} > i_{\text{eff,OX}}$, inward attraction outweighs centrifugal force plus cross-sectional expansion across $r_O < r < r_X$, so even without any outer hill on dashed $\Phi_{\text{eff}}(r)$, \textbf{solid $\Psi(r)$ exhibits two sonic critical points} (Eq. (15), $r_{\text{eq}} < r_O < r_X$, with $r_O \approx r_{\text{eq}}$ for cold thin rings $c_T \ll v_\phi$): an inner minimum (\textbf{sonic vortex center / O-point $r_O$}) and an outer maximum (\textbf{transonic saddle / X-point $r_X$}, acting as a thermal sonic barrier). At zero radial flow ($v_r = 0,\ \mathcal{M}_r = 0$ along the bottom axis), hydrostatic active money density $\rho$ peaks at $r_{\text{eq}}$, and small radial disturbances around this ring generate time-dependent subsonic radial eigenmodes near $v_r = 0$ (Section 3.2; Figure 2 and Figure 3a). For steady non-zero-flux flows ($\dot{M} \neq 0$), the vermilion critical trajectory through $(r_X, 1)$---the unique \textbf{transonic separatrix} ($H = H_X \equiv [\Psi(r_X) - \Psi(r_O)]/c_T^2$) crossing smoothly between $\mathcal{M}_r < 1$ and $\mathcal{M}_r > 1$ inside the disk, with its upward branch ($v_r > 0$) giving the outward wind solution and its downward branch ($v_r < 0$) giving the inward accretion solution---partitions the phase plane into:
\end{itemize}
(i) \textbf{Below and above the separatrix ($H > H_X$, sub-critical across $r_X$, $\dot{M} < \dot{M}_{\text{crit}}(r_X)$)}: Contours clearing the outer saddle $r_X$ without crossing $\mathcal{M}_r = 1$ there. Defining $H_{\text{in}} \equiv [\Psi(r_0) - \Psi(r_O)]/c_T^2$ at the inner boundary (where the centrifugal wall raises $H_{\text{in}} > H_X$ in Figure 1a), trajectories with \textbf{$H > \max(H_X, H_{\text{in}})$} never cross $\mathcal{M}_r = 1$ anywhere on $r \ge r_0$ and connect all the way to $r = r_0$, comprising \textbf{globally subsonic breeze/settling solutions} below ($\mathcal{M}_r < 1$ across $[r_0, \infty)$, dashed blue, under finite outer back-pressure $p_\infty > 0$) and \textbf{globally supersonic through-flows} above ($\mathcal{M}_r > 1$ across $[r_0, \infty)$), whereas intermediate contours $H_X < H < H_{\text{in}}$ pass subsonically under $r_X$ but still hit $\mathcal{M}_r = 1$ and fold back against the inner centrifugal wall at $r \in (r_0, r_O)$ before reaching $r_0$.
(ii) \textbf{Inner-left region ($H < H_X,\ r < r_X$, closed bluish-green dash-dot loops)}: Contours encircling $(r_O, 1)$ trapped inside the barrier $r_X$.
(iii) \textbf{Outer-right wedge ($H < H_X,\ r > r_X$, short-dashed purple)}: Super-critical flux contours ($\dot{M} > \dot{M}_{\text{crit}}(r_X)$) folding back vertically at $\mathcal{M}_r = 1$ ($d\mathcal{M}_r/dr = \infty$) with no global single-valued steady connection to $r < r_X$ (sonic choking).
\begin{itemize}
\item \textbf{Economic interpretation}: During tranquil periods of sufficiently high borrowing rates, debt-service pull balances the centrifugal barrier of commercial circulation to retain working capital securely within productive corporate industry (inner confinement (ii)), while back-and-forth oscillations of this ring manifest as \textbf{normal medium-term business fluctuations}. Modest cross-sector capital movements remain price- and yield-regulated, representing \textbf{gradual portfolio reallocation} (globally subsonic flows (i)). At the same time, the critical separatrix marks the threshold beyond which overheating or acute credit stress overrides price feedback, launching either \textbf{speculative asset-bubble outflow} into high-risk markets (outward branch) or \textbf{crisis flight to safe bank liquidity} (inward branch, generating a downstream liquidity freeze; our single-velocity model switches temporally between expansion outflow and crisis retreat, with simultaneous coexistence discussed in Section 5.1).
\end{itemize}
\item \textbf{Post-saddle-node O--X collapse regime (Figure 1b, $i_{\text{eff}} < i_{\text{eff,OX}}$, i.e., shallow well $\Delta\Phi_{\text{well}} < 2 c_T^2$)}:
\begin{itemize}
\item \textbf{Physical phase-space structure (saddle-node annihilation and two remaining contour classes)}: Lowering $i_{\text{eff}}$ (or raising $\ell$ or $c_T$) shallows $\Delta\Phi_{\text{well}}$ until $r_O$ and $r_X$ on solid $\Psi(r)$ merge and annihilate at $r_{\text{OX},*} = \ell/c_T$ when $i_{\text{eff}} = i_{\text{eff,OX}}$ ($\Delta\Phi_{\text{well}} = 2 c_T^2$, \textbf{saddle-node bifurcation}). For $i_{\text{eff}} < i_{\text{eff,OX}}$ (Figure 1b), even though dashed $\Phi_{\text{eff}}(r)$ retains a shallow valley $r_{\text{eq}}$, centrifugal force plus thermal expansion exceed inward attraction at every radius so solid $\Psi(r)$ decreases monotonically everywhere ($-d\Psi/dr > 0$). \textbf{Both the closed interior confinement loop around $r_O$ and the interior saddle crossing at $r_X$ disappear}, leaving two contour classes on $r \ge r_0$ separated by the inner-boundary sonic contour $H_{\text{crit}}$ through $(r_0, 1)$:
\end{itemize}
(i) \textbf{Sub-critical flux ($H > H_{\text{crit}}$, $\dot{M} < \dot{M}_{\max}(r_0)$)}: Non-crossing \textbf{globally subsonic decelerating breeze solutions} ($\mathcal{M}_r < 1$ across $[r_0, \infty)$ starting from $\mathcal{M}_r(r_0) < 1$ at $r = r_0$, dashed blue, for finite outer pressure $p_\infty > 0$) and \textbf{globally supersonic solutions} ($\mathcal{M}_r > 1$), bounded at $H = H_{\text{crit}}$ (solid vermilion curve tangent to $r = r_0$ at $(r_0, 1)$) by two critical arms emanating from $\mathcal{M}_r(r_0) = 1$: the upper arm ($\mathcal{M}_r \ge 1$, with arrow) expanding supersonically across $r > r_0$ into low outer pressure $p_\infty \to 0$, and the lower critical-breeze arm ($\mathcal{M}_r \le 1$) separating the subsonic breeze domain ($H > H_{\text{crit}}$) below it from the choked domain ($H < H_{\text{crit}}$) above and to its right.
(ii) \textbf{Choked fold-back domain ($H < H_{\text{crit}}$, $\dot{M} > \dot{M}_{\max}(r_0)$, representative short-dashed purple C-curve)}: Unlike the subsonic breeze in (i) which reaches $r = r_0$, here the forced flux exceeds the inner-throat limit $\dot{M}_{\max}(r_0)$; although the wider outer circumference $2\pi r$ admits a local $\mathcal{M}_r < 1$ lower arm at large $r$, tracing that arm inward hits $\mathcal{M}_r = 1$ vertically ($|d\mathcal{M}_r/dr| \to \infty$) at a turnaround radius $r_{\text{turn}} > r_0$ and folds onto the $\mathcal{M}_r > 1$ arm, leaving a solution-free inner gap $r_0 \le r < r_{\text{turn}}$ with no steady connection to $r_0$ (so a large released mass evolves as a non-stationary expansion flow).
\begin{itemize}
\item \textbf{Economic interpretation}: Once effective borrowing rates fall below $i_{\text{eff,OX}}$ (or an overheating boom boosts commercial turnover and risk appetite), debt-service costs can no longer hold working capital within the productive corporate sector. If outer equity or real-estate markets are already crowded and richly valued, price and yield adjustments moderate the outflow into a \textbf{sustained, gradual portfolio shift} out of real industry into risk assets (corresponding to subsonic branch (i)). Conversely, if outer speculative markets are newly opened and uncrowded, or if aggressive rate cuts and credit expansion abruptly unleash a large pool of previously retained corporate funds, capital rushes outward faster than market price adjustment can restrain it---driving a \textbf{time-dependent speculative asset bubble} (corresponding to the supersonic outflow in (i) and the non-stationary expansion flow in (ii), simulated dynamically in Section 4, Run B).
\end{itemize}
\end{enumerate}
Thus, without introducing any extra length-scale parameter, the minimal axisymmetric rotating economic disk (Eqs. (12)--(15)) captures the qualitative skeleton of all three phenomena unexplained by non-rotating models in Section 2.2(3)---calm-period capital retention in real industry, medium-term business cycles (Phenomenon 1), and dual-pathway asset bubbles (Phenomenon 2). \textbf{Section 3.2} quantifies the radial eigenmodes of the production ring in the confined regime (\textbf{Figure 1a}), and \textbf{Section 3.3} quantifies the O--X sonic-barrier collapse (\textbf{Figure 1a to 1b}).

\begin{figure}[htbp]
\centering
\includegraphics[width=\textwidth]{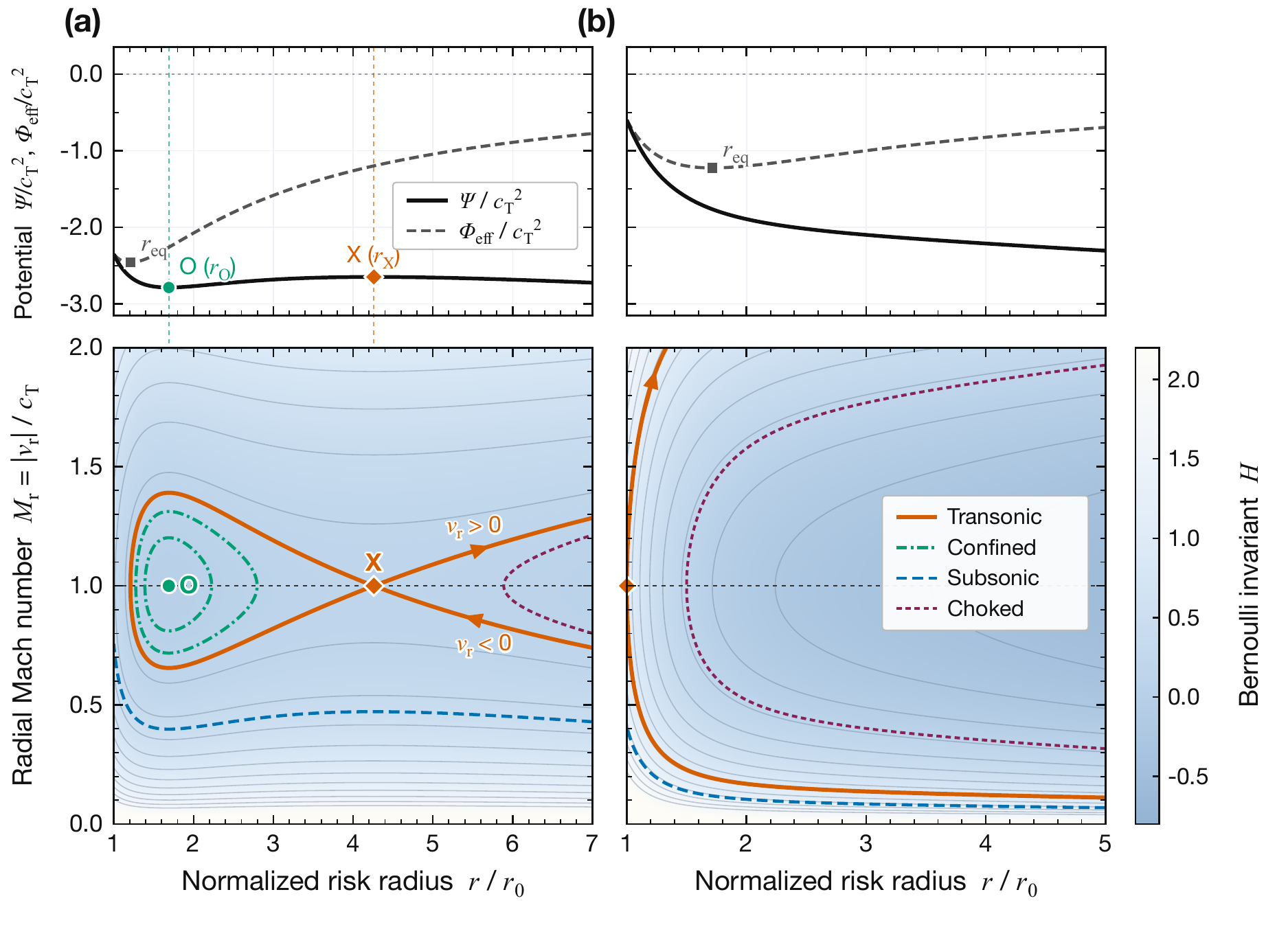}
\caption{Normalized potentials and steady isothermal transonic phase portraits on a 2D axisymmetric rotating economic disk ($\nu = 1$) under the inverse-distance potential Eq. (13) across the physical domain $r/r_0 \ge 1$ at dimensionless angular momentum $\ell^2/(c_T^2 r_0^2) = 7.20$ (critical sonic-barrier threshold $\alpha i_{\text{eff,OX}}/(c_T^2 r_0) = 2\sqrt{7.20} \approx 5.37$). Top panels show the steady-flow potential $\Psi(r)/c_T^2$ (solid black) and mechanical effective potential $\Phi_{\text{eff}}(r)/c_T^2$ (dashed dark gray; horizontal thin gray dotted line marks $\Phi_{\text{eff}}(\infty) = 0$) from Eq. (14). Bottom panels show contours of the normalized Bernoulli invariant $H(r, \mathcal{M}_r) = \frac{1}{2}(\mathcal{M}_r^2 - 1) - \ln\mathcal{M}_r + [\Psi(r) - \Psi_{\text{ref}}]/c_T^2$ (background shading and colorbar) in the radial Mach phase plane $(r/r_0, \mathcal{M}_r)$ ($\mathcal{M}_r = |v_r|/c_T$; dotted black horizontal line marks the sonic line $\mathcal{M}_r = 1$). \textbf{(a) Normal confined regime} ($\alpha i_{\text{eff}}/(c_T^2 r_0) = 5.95 > 5.37$, $u = i_{\text{eff}}/i_{\text{eff,OX}} = 1.11$; $\Psi_{\text{ref}} = \Psi(r_O)$): $\Phi_{\text{eff}}/c_T^2$ has a single deep well at $r_{\text{eq}}/r_0 = 1.21$ (dark-gray square, hydrostatic density peak, $\Delta\Phi_{\text{well}}/c_T^2 > 2$) and approaches $0$ monotonically as $r \to \infty$, whereas $\Psi/c_T^2$ exhibits both an inner sonic vortex center $\text{O}$ ($r_O/r_0 = 1.69$, bluish-green circle) and an outer sonic saddle $\text{X}$ ($r_X/r_0 = 4.26$, vermilion diamond, thermal sonic barrier). In the phase plane, the solid vermilion transonic separatrix ($H = H_X$, crossing $\text{X}$ with arrows indicating the outward wind branch $v_r > 0$ and inward accretion branch $v_r < 0$) partitions closed inner confinement loops around $\text{O}$ (bluish-green dash-dot, $H < H_X, r < r_X$; normal business cycles correspond to time-dependent subsonic ring eigenmodes near $\mathcal{M}_r \approx 0$, Figures 2 and 3a), globally subsonic breeze solutions reaching $r/r_0 = 1$ with $\mathcal{M}_r < 1$ everywhere (blue dashed, $H > \max(H_X, H_{\text{in}})$, where $H_{\text{in}} \equiv [\Psi(r_0) - \Psi(r_O)]/c_T^2$; background gray contours in $H_X < H < H_{\text{in}}$ clear $\text{X}$ but fold across $\mathcal{M}_r = 1$ at the inner centrifugal wall $r < r_O$) and upper supersonic branches, and a representative choked contour in the outer wedge folding vertically across $\mathcal{M}_r = 1$ (purple short-dashed, $H < H_X, r > r_X$). \textbf{(b) Post-saddle-node O--X collapse regime} ($\alpha i_{\text{eff}}/(c_T^2 r_0) = 4.20 < 5.37$, $u = 0.78$; $\Psi_{\text{ref}} = \Psi(r_{\text{eq}})$; horizontal axis zoomed to $r/r_0 \in [1, 5]$ to resolve the inner region): Lowering $i_{\text{eff}}$ (or raising turnover $\ell$) shallows the well of $\Phi_{\text{eff}}/c_T^2$ ($r_{\text{eq}}/r_0 = 1.71$, dark-gray square) and annihilates $(\text{O}, \text{X})$ on $\Psi/c_T^2$ ($-d\Psi/dr > 0$ everywhere), eliminating interior confinement and leaving the critical boundary contour $H = H_{\text{crit}}$ tangent to $(1, 1)$ (vermilion diamond and solid curve: upper supersonic outflow arm $\mathcal{M}_r \ge 1$ with arrow, and lower critical-breeze arm $\mathcal{M}_r \le 1$ separating the subsonic and choked domains), globally subsonic breeze solutions below it connected to $r/r_0 = 1$ (blue dashed, $H > H_{\text{crit}}, \mathcal{M}_r < 1$), and a representative choked C-contour folding vertically across $\mathcal{M}_r = 1$ at $r_{\text{turn}} > r_0$ without reaching $r/r_0 = 1$ (purple short-dashed, $H < H_{\text{crit}}$, driving non-stationary outward expansion upon ring release).}
\label{fig:1}
\end{figure}
\subsection{Dynamics of the Confined Regime (Figure 1a): Medium-Term Business Cycles as Pressure-Elongated Epicyclic Oscillations in a Central Force Field (Physical Interpretation of Phenomenon 1)}
\subsubsection{Stationary Equilibrium Production Ring and Three Radial Economic Zones}
We first quantify the stationary ($v_r = 0$) \textbf{active money density $\rho_0(r)$} (where subscript $0$ denotes the unperturbed stationary state) in the normal confined regime $i_{\text{eff}} > i_{\text{eff,OX}}$ ($\Delta\Phi_{\text{well}} > 2 c_T^2 = 2 T_0$, Figure 1a). Integrating hydrostatic-centrifugal balance $\frac{1}{\rho_0}\frac{dp_0}{dr} + \frac{d\Phi_{\text{eff}}}{dr} = 0$ ($p_0 = T_0\rho_0$) at uniform temperature $T_0 = c_T^2$ and specific angular momentum $\ell_0$ yields

\[
\rho_0(r) = \rho_0(r_{\text{eq}})\exp\!\left[-\frac{\Phi_{\text{eff}}(r) - \Phi_{\text{eff}}(r_{\text{eq}})}{T_0}\right],
\]
so active money density $\rho_0(r)$ in a low-temperature tranquil economy ($\Delta\Phi_{\text{well}}/T_0 \gg 2$) is concentrated around its peak $r = r_{\text{eq}}$ as an annular \textbf{equilibrium production ring} (discrete ring-mass eigenmodes are defined on an effective ring-confinement domain $r \in [r_0, r_{\text{ring}}]$ inside the sonic barrier $r_X$ enclosing the bulk [e.g. $>99\%$] of equilibrium ring mass with zero-flux boundary conditions $\delta v_r(r_0) = \delta v_r(r_{\text{ring}}) = 0$; extending the outer boundary into the tenuous $\rho_0 \to 0$ far tail introduces long-period acoustic modes of the near-vacuum halo unrelated to the ring's mass motion). Radially, the disk comprises (i) a non-producing \textbf{inner banking region} ($r_0 \le r < r_{\text{in}}$, $\eta_* \approx 0$), (ii) an intermediate \textbf{real corporate production belt} surrounding this ring ($r_{\text{in}} \le r < r_{\text{out}}$, where $\eta_* > 0$ supports azimuthal cross-sectional transaction flow $\Phi_Y(t) = \int \eta(r,t)v_\phi(r,t)\,dr$ [unit: real goods $\text{yr}^{-1}$]), and (iii) an \textbf{outer high-risk asset zone} ($r \ge r_{\text{out}}$, small $\eta_*$).

\subsubsection{Linearized Radial Perturbations, Epicyclic Oscillation Periods, and Period Elongation (Figure 2)}
We next analyze small radial oscillations around this stationary production ring $\rho_0(r)$. Linearizing small adiabatic radial perturbations $\rho(r,t) = \rho_0(r) + \delta\rho(r)e^{-i\omega t},\ v_r(r,t) = \delta v_r(r)e^{-i\omega t}$ ($\delta\ell = 0$, adiabatic sound speed $c_{s0}^2 = \gamma T_0$) via the polar continuity equation $\partial_t\delta\rho + r^{-1}\partial_r(r\rho_0\,\delta v_r) = 0$ and the radial Euler equation yields a Sturm--Liouville eigenvalue problem self-adjoint under weight $r\rho_0(r)$:

\begin{equation}\label{eq:16}
-\frac{1}{\rho_0}\frac{d}{dr}\!\left[\frac{c_{s0}^2\rho_0}{r}\frac{d}{dr}\!\left(r\,\delta v_r\right)\right] + \left[\Phi_{\text{eff}}''(r) - \frac{\Phi_{\text{eff}}'(r)}{r}\right]\delta v_r = \omega^2\,\delta v_r.
\end{equation}
Why are radial oscillations ($\delta v_r \neq 0$) governed by the valley $r_O$ of $\Psi(r)$ even though static density $\rho_0(r)$ peaks at $r_{\text{eq}}$? When an annular ring shifts outward by $+\delta r$ on a 2D disk, stretching its circumference $2\pi r$ produces geometric rarefaction (and inward compression) via continuity: combining $\rho_0(r) \propto \exp[-\Phi_{\text{eff}}(r)/T_0]$ with $\Psi(r) \equiv \Phi_{\text{eff}}(r) - T_0\ln(r/r_0)$ (Eq. (14)) gives $r\rho_0(r) \propto \exp[-\Psi(r)/T_0]$, i.e., $\frac{d\ln(r\rho_0)}{dr} = -\frac{\Psi'(r)}{T_0}$, so in the isothermal perturbation limit ($\gamma \to 1,\ c_{s0}^2 \to T_0 = c_T^2$) Eq. (16) rewrites identically as

\[
-\frac{d}{dr}\!\left[\frac{c_T^2}{r\rho_0}\frac{d}{dr}\!\left(r\rho_0\,\delta v_r\right)\right] = -c_T^2\,\delta v_r'' + \Psi'(r)\,\delta v_r' + \Psi''(r)\,\delta v_r = \omega^2\,\delta v_r.
\]
In the cold thin-ring limit ($c_T \ll v_{\phi,O}$) of nearly uniform radial sloshing ($\delta v_r \approx \text{const}$), evaluating at $\Psi'(r_O) = 0$ gives the local frequency benchmark $\omega_1^2 \approx \Psi''(r_O)$ around $r = r_O$ (alongside higher breathing/acoustic modes $\omega_2, \omega_3, \dots$, damped in the anharmonic well by radial phase mixing and acoustic dispersion).

Evaluating the valley-bottom curvature $\kappa_\Psi^2 \equiv \Psi''(r_O)$ of Eq. (14) via $\Psi'(r_O) = 0$ ($\alpha i_{\text{eff}}/r_O = v_{\phi,O}^2 + c_T^2$, where $v_{\phi,O} \equiv \ell_0/r_O$ and $\Omega_O \equiv \ell_0/r_O^2$), together with its zero-pressure limit ($c_T \to 0,\ r_O \to r_{\text{eq}}$, $\kappa_0 \equiv \sqrt{\Phi_{\text{eff}}''(r_{\text{eq}})}$), yields the local radial period $T_\Psi \equiv 2\pi/\kappa_\Psi$:

\begin{equation}\label{eq:17}
\begin{aligned}
\kappa_\Psi^2 &\equiv \left.\frac{d^2\Psi}{dr^2}\right|_{r_O} = \Omega_O^2\left(1 - \frac{c_T^2}{v_{\phi,O}^2}\right), \\
T_\Psi &= \frac{T_{\text{orb}}(r_O)}{\sqrt{1 - c_T^2/v_{\phi,O}^2}} \xrightarrow{c_T \to 0} T_{\text{epi}} = T_{\text{orb}}(r_{\text{eq}}) = \frac{2\pi\,\ell_0^3}{(\alpha i_{\text{eff}})^2}.
\end{aligned}
\end{equation}
Recall from Table 1 the four subscripted periods (distinct from bare temperature $T$): $T_{\text{orb}}(r) \equiv 2\pi/\Omega(r) = 2\pi r^2/\ell_0$ is the azimuthal orbital period (\textbf{firm-level single-loop capital-turnover period} over one procurement--production--sales--collection cycle); $T_{\text{epi}} \equiv 2\pi/\kappa_0$ is the \textbf{zero-pressure ($c_T = 0$) epicyclic radial period} around $r_{\text{eq}}$ ($= T_{\text{orb}}(r_{\text{eq}})$ under the $1/r^2$ central force of Eq. (13), where closed elliptical orbits satisfy $\kappa_0 = \Omega_{\text{eq}}$; modified at finite screening $r_s$ in Section 4.1); $T_\Psi \equiv 2\pi/\kappa_\Psi$ is the \textbf{local finite-pressure ($c_T > 0$) radial period} around $r_O$ (Eq. (17)); and $T_{\text{cycle}} \equiv 2\pi/\omega_1$ is the \textbf{fundamental radial period of the finite-width production ring} on $[r_0, r_{\text{ring}}]$ (Eq. (16) and Section 4 Run A), representing the \textbf{macroeconomic medium-term business-cycle period}. Unlike models relying on exogenous shocks or imposed lags, Eqs. (16) and (17) interpret medium-term business cycles mechanically as \textbf{radial epicyclic oscillations of productive capital rotating in the central interest-rate force field}.

In terms of the normalized borrowing rate $u \equiv i_{\text{eff}}/i_{\text{eff,OX}} = \alpha i_{\text{eff}}/(2 c_T \ell_0) > 1$ (Eq. (15), for which $c_T/v_{\phi,O} = u - \sqrt{u^2 - 1}$ and $r_O/r_{\text{eq}} = 2u(u - \sqrt{u^2 - 1})$), \textbf{Figure 2} plots the period ratios $T_\Psi/T_{\text{orb}}(r_{\text{eq}})$ and $T_\Psi/T_{\text{orb}}(r_O)$ together with the normalized outer sonic-barrier height $\Delta\Psi/c_T^2$ (Section 3.3, Eq. (18)), clarifying two key properties of Phenomenon 1:

\begin{enumerate}
\item \textbf{Period elongation beyond firm capital turnover by portfolio-diversification pressure ($c_T > 0 \implies T_{\text{cycle}} > T_\Psi > T_{\text{orb}}$)}: Without portfolio-diversification pressure ($c_T = 0$), radial investment swings would match the multiyear firm turnover period, $T_{\text{epi}} = T_{\text{orb}}(r_{\text{eq}})$ (horizontal $1.0$ dashed baseline in Figure 2). Once $c_T > 0$, circumferential widening shifts the oscillation center outward to $r_O > r_{\text{eq}}$ ($T_{\text{orb}}(r_O) > T_{\text{orb}}(r_{\text{eq}})$) while pressure softens valley curvature by $(1 - c_T^2/v_{\phi,O}^2) < 1$ (Eq. (17); bluish-green dashed curve in Figure 2), giving $T_\Psi > T_{\text{orb}}(r_O) > T_{\text{orb}}(r_{\text{eq}})$ (solid vermilion curve $> 1$ in Figure 2). Furthermore, because the outer slope of $\Psi(r)$ toward $r_X$ is much gentler than the steep inner centrifugal wall (Figure 1a), a finite-thickness warm ring samples weaker outer restoring pull during outward excursions and satisfies $T_{\text{cycle}} > T_\Psi > T_{\text{orb}}$ (e.g., $T_{\text{orb}}(r_{\text{eq}}) = 6.10\text{ yr} < T_\Psi = 6.28\text{ yr} < T_{\text{cycle}} = 7.11\text{ yr}$ at $r_s \to \infty$ in Appendix B, Table B1): finite portfolio dispersion in risk space naturally makes collective investment cycles slower than firm-level capital turnover.
\item \textbf{Further elongation under low borrowing interest rates ($i_{\text{eff}} \downarrow \implies u \downarrow$, Figure 2)}: Lowering $i_{\text{eff}}$ at fixed $\ell_0$ stretches the cycle period in two stages. First, weaker inward pull shifts the equilibrium ring outward ($r_{\text{eq}} = \ell_0^2/(\alpha i_{\text{eff}}) \propto i_{\text{eff}}^{-1}$), lengthening the underlying orbital/epicyclic timescale itself as $T_{\text{epi}} = T_{\text{orb}}(r_{\text{eq}}) \propto i_{\text{eff}}^{-2}$ (Eq. (17)). Second, as $i_{\text{eff}} \to i_{\text{eff,OX}}^+$ ($u \to 1^+$), $r_O$ and $r_X$ approach their merger radius $r_{\text{OX},*} = \ell_0/c_T$ ($\Delta\Psi/c_T^2 \to 0$, purple dash-dot curve in Figure 2; Section 3.3) where $c_T/v_{\phi,O} \to 1$ flattens the valley bottom ($\kappa_\Psi \to 0$), causing the ratio $T_\Psi/T_{\text{orb}}$ itself to diverge (Figure 2). Economically, low interest rates spread working capital into higher-risk tiers while weakening the debt-service pull that draws overextended investment back, prolonging each macroeconomic expansion--contraction swing.
\end{enumerate}
\begin{figure}[htbp]
\centering
\includegraphics[width=0.65\textwidth]{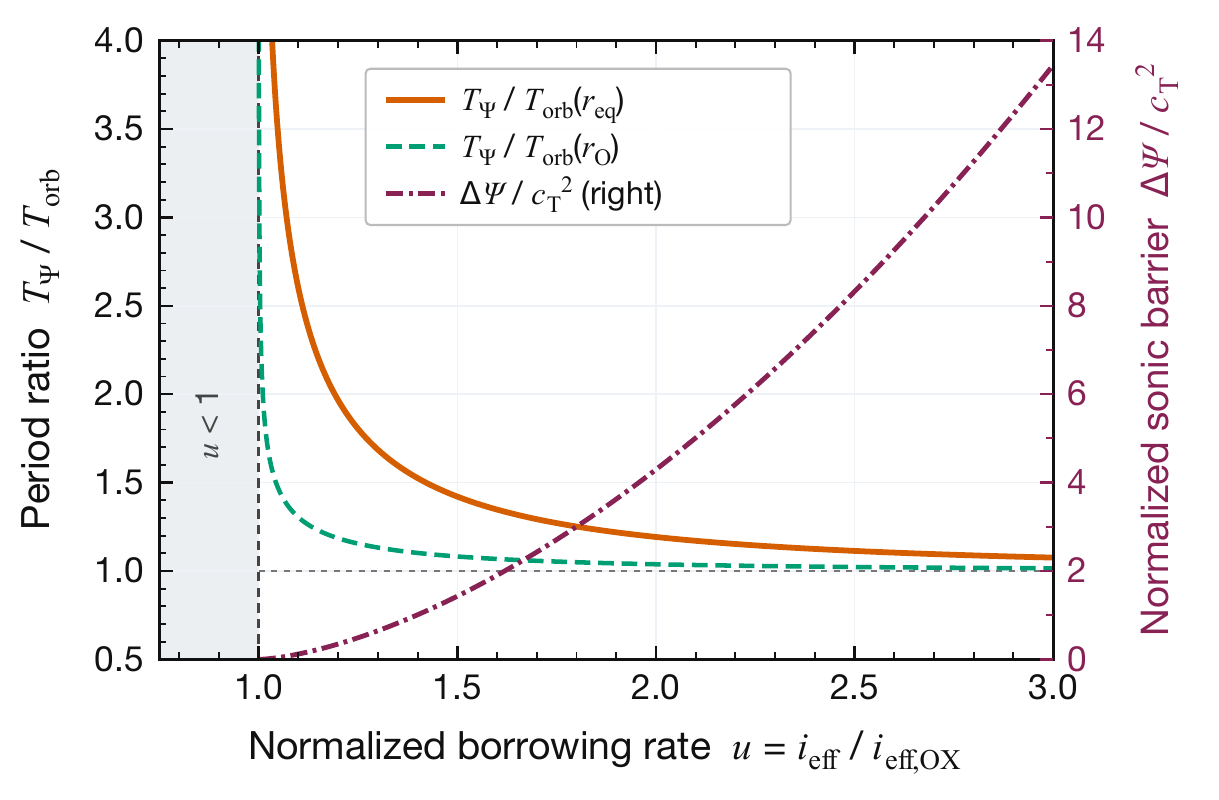}
\caption{Dimensionless analytical solutions (Eqs. (17) and (18)) as functions of the normalized effective borrowing rate $u \equiv i_{\text{eff}}/i_{\text{eff,OX}} = \alpha i_{\text{eff}}/(2 c_T \ell_0)$ on the rotating economic disk under Eq. (13). Left axis: total radial-to-orbital period ratio $T_\Psi/T_{\text{orb}}(r_{\text{eq}})$ (solid vermilion) and pure valley-curvature factor $T_\Psi/T_{\text{orb}}(r_O) = (1 - c_T^2/v_{\phi,O}^2)^{-1/2}$ (dashed bluish-green; horizontal gray dashed line at $1.0$ marks the zero-pressure limit $c_T = 0$ where $\kappa_0 = \Omega_{\text{eq}} \implies T_{\text{epi}} = T_{\text{orb}}$). Right axis: normalized outer sonic-barrier height $\Delta\Psi/c_T^2$ from Section 3.3, Eq. (18) (purple dash-dot). The gray shaded region ($u < 1$, bounded by the vertical dashed critical line $u = 1$) marks the post-saddle-node regime without interior $\text{O}$--$\text{X}$ confinement (Figure 1b), showing that period divergence ($T_\Psi/T_{\text{orb}} \to \infty$) and sonic-barrier collapse ($\Delta\Psi \to 0$) as $u \to 1^+$ are dual manifestations of the same $\text{O}$--$\text{X}$ saddle-node bifurcation.}
\label{fig:2}
\end{figure}
\subsection{Dynamics of Sonic-Barrier Collapse (Figure 1a to 1b): Unified Bifurcation Criterion for Low-Rate and Productivity-Driven Asset Bubbles (Physical Interpretation of Phenomenon 2)}
We next quantify the transition from Figure 1a to Figure 1b introduced in Section 3.1---specifically, how the height of the outer thermal sonic barrier $\Delta\Psi \equiv \Psi(r_X) - \Psi(r_O)$ on solid $\Psi(r)$ diminishes and vanishes as $i_{\text{eff}}$ approaches the critical rate $i_{\text{eff,OX}} = 2 c_T \ell / \alpha$ of Eq. (15). Defining the dimensionless interest-rate ratio $u \equiv i_{\text{eff}} / i_{\text{eff,OX}} = \alpha i_{\text{eff}} / (2 c_T \ell) = \sqrt{\Delta\Phi_{\text{well}} / (2 c_T^2)} \ge 1$, Eqs. (14) and (15) yield the exact normalized sonic-barrier height $\Delta\Psi / c_T^2$ and the critical O--X merger radius $r_{\text{OX},*}$ at $u = 1$:

\begin{equation}\label{eq:18}
\begin{aligned}
\frac{\Delta\Psi}{c_T^2} &= 2\left[u\sqrt{u^2 - 1} - \ln\!\left(u + \sqrt{u^2 - 1}\right)\right], \\
u &\equiv \frac{i_{\text{eff}}}{i_{\text{eff,OX}}} = \frac{\alpha i_{\text{eff}}}{2 c_T \ell} \ge 1, \\
r_{\text{OX},*} &= \frac{\ell}{c_T}.
\end{aligned}
\end{equation}
In Eq. (18), $\Delta\Psi/c_T^2$ (plotted as the purple dash-dot curve in Figure 2) decreases monotonically as $u \to 1^+$, vanishing as $\Delta\Psi/c_T^2 \approx \frac{8\sqrt{2}}{3}(u - 1)^{3/2} \to 0$ when $r_O$ and $r_X$ merge and annihilate at $r_{\text{OX},*} = \ell/c_T = 2\,r_{\text{eq}}(i_{\text{eff,OX}})$ ($u = 1$). Because the single dimensionless control parameter $u = \alpha i_{\text{eff}} / (2 c_T \ell)$ governs barrier confinement, the minimal inverse-distance potential Eq. (13) and rotation unify both pathways of Phenomenon 2:

\begin{enumerate}
\item \textbf{Low-interest-rate capital outflow and asset-price inflation ($i_{\text{eff}} \downarrow \implies u \downarrow$)}: Physically, at fixed $\ell$ and $c_T$, lowering $i_{\text{eff}}$ toward $i_{\text{eff,OX}}$ ($u \to 1^+$) sharply depresses the sonic barrier $\Delta\Psi$ in Eq. (18), while $u < 1$ ($i_{\text{eff}} < i_{\text{eff,OX}}$) annihilates the interior $(r_O, r_X)$ pair and removes intermediate-radius confinement altogether (Figure 1b). Economically, prolonged monetary easing erodes the borrowing-cost restraint holding funds inside productive industry, spilling liquidity into outer high-risk asset markets where short-run physical supply is fixed (small $\eta_*$, such as real estate and existing equities) and inflating asset prices $P = \rho/\eta$ even while consumer-goods prices remain stable \cite{ref02}.
\item \textbf{Turnover- and risk-tolerance-driven outflow under normal policy rates ($\ell \uparrow,\ c_T \uparrow \implies i_{\text{eff,OX}} \uparrow \implies u \downarrow$)}: Because the critical denominator $i_{\text{eff,OX}} = 2 c_T \ell / \alpha$ in Eqs. (15) and (18) scales with both commercial circulation intensity $\ell$ and sound speed $c_T = \sqrt{T_0}$ (risk tolerance), a technological boom raising expected turnover ($\ell \uparrow$) or risk appetite ($c_T \uparrow$) raises $i_{\text{eff,OX}}$ and drives $u \to 1$ (or $u < 1$) even when policy rates $i_{\text{eff}}$ remain at normal levels.
\end{enumerate}
At the same time, Eqs. (15) and (18) reveal a clear \textbf{quantitative limitation of the pure inverse-distance potential Eq. (13)}: in a cold rotationally supported production ring ($c_T \ll v_{\phi,O} \approx \alpha i_{\text{eff}}/\ell$), the tranquil outer sonic point retreats to very large radius $r_X \approx (\alpha i_{\text{eff}})/c_T^2 \approx (v_{\phi,O}/c_T)^2 r_O \gg r_O$ and the critical-to-normal rate ratio $i_{\text{eff,OX}}/i_{\text{eff},0} \approx 2 c_T / v_{\phi,O} \ll 1$ becomes unrealistically low, because Eq. (13) idealizes bank credit monitoring and interest discipline as reaching arbitrarily distant speculative markets ($r \to \infty$) without exponential attenuation. In Section 4, we remove this idealization by introducing a finite reach of bank credit monitoring and testing its quantitative impact systematically against the inverse-distance model of Section 3.

\section{Concrete Applications of the Axisymmetric Rotating Economic Disk Model}
\subsection{Finite Credit-Monitoring Reach (Yukawa-Screened Potential) and Simulation Scenarios (Table 2)}
In actual financial markets, banks directly audit borrower cash flows and collateral in nearby corporate lending ($r \lesssim r_s$) so rate hikes pull funds back reliably, whereas in distant, opaque speculative asset markets ($r \gg r_s$, driven by capital-gain expectations) direct bank credit discipline attenuates. As the minimal extension capturing this \textbf{finite reach (screening length $r_s$) of bank credit monitoring} (recovering Eq. (13) as $r_s \to \infty$), we adopt a \textbf{Yukawa-screened borrowing potential} analogous to Debye screening in plasmas:

\begin{equation}\label{eq:19}
\Phi(r; i_{\text{eff}}, r_s) = -\frac{\alpha i_{\text{eff}}}{r}\exp\!\left(-\frac{r}{r_s}\right).
\end{equation}
Evaluating the extremum (radial force-balance) condition $d\Phi_{\text{eff}}/dr = 0$ of the mechanical effective potential $\Phi_{\text{eff}}(r) = \Phi(r; i_{\text{eff}}, r_s) + \ell^2/(2r^2)$ yields the relation determining the equilibrium radius:

\begin{equation}\label{eq:20}
r\left(1 + \frac{r}{r_s}\right)\exp\!\left(-\frac{r}{r_s}\right) = \frac{\ell^2}{\alpha i_{\text{eff}}}.
\end{equation}
Introducing a finite screening length $r_s < \infty$ (dimensionless screening ratio $\xi_0 \equiv r_{\text{eq}}/r_s > 0$) modifies two quantitative features relative to the unscreened baseline of Section 3 ($r_s \to \infty$): \textbf{(1) the epicyclic radial oscillation period $T_{\text{epi}}$ of the real production ring}, and \textbf{(2) the outer potential barrier and critical interest rate for bubble outflow}. First, because exponential screening softens the curvature $\kappa_0^2 = \Phi_{\text{eff}}''(r_{\text{eq}})$ of the effective potential well, the zero-pressure ($c_T = 0$) equality $T_{\text{epi}} = T_{\text{orb}}$ of Eq. (17) is lifted, making the epicyclic period itself longer than the orbital rotation period across $0 < \xi_0 < \varphi$ (golden ratio $\varphi \equiv \frac{1+\sqrt{5}}{2} \approx 1.618$):

\begin{equation}\label{eq:21}
\frac{T_{\text{epi}}}{T_{\text{orb}}(r_{\text{eq}})} = \left(1 - \frac{\xi_0^2}{1 + \xi_0}\right)^{-1/2} > 1.
\end{equation}
Second, because screened attraction decays faster than centrifugal support at large radii $r \gg r_s$, the mechanical potential $\Phi_{\text{eff}}(r)$ itself acquires an outer local maximum---a \textbf{Roche barrier $r_{\text{hill}}$}---and the inner valley $r_{\text{eq}}$ merges and annihilates with $r_{\text{hill}}$ at the golden-ratio radius $r_* = \varphi r_s$ ($\max[\xi(1+\xi)e^{-\xi}] = \varphi^3 e^{-\varphi} \approx 0.8400$ on the left-hand side of Eq. (20)) at a \textbf{critical mechanical borrowing rate $i_{\text{eff,crit}}(r_s)$}:

\begin{equation}\label{eq:22}
i_{\text{eff,crit}}(r_s) = \frac{\ell^2}{\varphi^3 e^{-\varphi}\,\alpha r_s} \approx 1.190\,\frac{\ell^2}{\alpha r_s},
\end{equation}
where $r_{\text{eq}} < r_O < r_X < r_{\text{hill}}$ and $i_{\text{eff,OX}}(r_s) > i_{\text{eff,crit}}(r_s)$ hold for any $c_T > 0$, and $\kappa_0 \propto (i_{\text{eff}} - i_{\text{eff,crit}})^{1/4} \to 0$ as $i_{\text{eff}} \to i_{\text{eff,crit}}$ ($\xi_0 \to \varphi$).

To investigate time-dependent nonlinear advection, compression, and capacity saturation under Eq. (19), we numerically integrate the conservative 1D axisymmetric CEHD Euler system ($\gamma = 5/3$) coupled with Eq. (2) using a second-order well-balanced finite-volume scheme adapting the shallow-water hydrostatic reconstruction principle of Audusse et al. \cite{ref44} to our polar compressible Euler system (\textbf{the full conservative PDE system [Eq. (A1)], spatial supply-ceiling profile $\eta_*(r)$ and real activity index [Eqs. (A2)--(A3)], injection and relaxation schedules, boundary conditions, and conservation/grid-convergence verification [Table A1] are presented in Appendix A}). Across the computational domain $r \in [1.00, 12.90]\,r_0$, $r \in [1.00, 1.46)\,r_0$ corresponds to the non-producing \textbf{inner banking region (bank-core zone)} ($\eta_* \to 0$), $r \in [1.46, 2.75)\,r_0$ to the \textbf{real corporate production belt} ($\eta_* \approx \eta_{*,0}$), and $r \ge 2.75\,r_0$ to the \textbf{outer risk-asset zone} ($\eta_* \to 0$, with the outer cutoff of Eq. (A2) matched directly to $2.75\,r_0$).

The baseline parameters in Table 2 are chosen on clear physical and economic grounds. First, for spatial scales, taking the inner radius $r_0$ as our risk-distance unit, we place the tranquil production ring centrally within the corporate belt at $r_{\text{eq},0} = 1.80\,r_0$ and adopt an intermediate credit-monitoring screening length $r_s = 3.60\,r_0$ ($\xi_0 = 0.50$) that covers the corporate belt ($r < 2.75\,r_0$) while attenuating across outer speculative asset markets ($r_s$ is varied systematically from $\infty$ to $2.40\,r_0$ in Appendix B). Second, for time and interest-rate scales, setting the zero-pressure epicyclic frequency at $\xi_0 = 0.50$ to $\kappa_0 = 0.94\text{ yr}^{-1}$ ($T_{\text{epi}} = 2\pi/\kappa_0 = 6.68\text{ yr}$) fixes the single-loop productive capital-turnover period $T_{\text{orb}} = 6.10\text{ yr}$ ($\Omega_0 = 1.030\text{ yr}^{-1}$) via Eq. (21) and $\ell_0 = r_{\text{eq},0}^2\Omega_0 = 3.34\,r_0^2/\text{yr}$, and adopting a typical tranquil private effective borrowing rate $i_{\text{eff},0} = 5.20\%\,\text{yr}^{-1}$ uniquely calibrates the coupling constant $\alpha = 130.7\,r_0^3/\text{yr}$ via force balance Eq. (20) ($\alpha$ is not an extra free parameter). Third, for thermodynamic and relaxation scales, we choose an isothermal sound speed $c_{T0} = 0.195\,r_0/\text{yr}$ satisfying cold rotational support ($c_{T0}/v_{\phi,0} \approx 0.105 \ll 1$, retaining over $99\%$ of tranquil funds inside $r < 2.75\,r_0$) with monatomic ideal-gas index $\gamma = 5/3$, and multi-quarter adjustment lags $\tau_\eta = 0.45\text{ yr}$ and $\tau_{\text{th}} = 0.65\text{ yr}$ for capacity utilization and market temperature.

To test the four macroeconomic phenomena of Section 1 cleanly by role, we conduct \textbf{two time-dependent numerical experiments (Run A and Run B)} (bottom rows of Table 2):

\begin{itemize}
\item \textbf{Run A (Tranquil single-perturbation experiment --- testing Phenomenon 1 [medium-term business cycles])}: Holding the effective borrowing rate constant at its normal level ($i_{\text{eff}} = 5.20\%$), we apply a single small Gaussian \textbf{outward initial velocity impulse} ($v_r(r, 0) = +0.12\,c_{s0}\exp[-\frac{1}{2}((r - r_{\text{eq},0})/(0.35\,r_0))^2]$, peak $12\%$ of the sound speed) around the stationary equilibrium ring at $t = 0$ and track its free response over $26\text{ yr}$. Economically, this outward velocity impulse represents a one-off temporary surge in corporate capital-expenditure appetite or demand stimulus that nudges capital allocation slightly toward higher-risk expansion, providing a clean control experiment to measure the autonomous oscillation period of the confined ring without varying interest rates.
\item \textbf{Run B (Two-phase easing-to-tightening cycle experiment --- testing Phenomena 2, 3, and 4)}: To track an end-to-end boom--bust transition, external financial conditions switch smoothly between two phases at $t = 1.40\text{ yr}$ (Appendix A.1). In \textbf{Phase 1 ($0 \le t < 1.40\text{ yr}$: monetary easing and credit injection)}, we impose a rate cut ($i_{\text{eff}} = 3.85\%$), a $+4\%$ rise in commercial turnover ($\ell_t = 1.04\,\ell_0$), slightly elevated ambient market temperature ($T_{\text{env}} = 1.05\,T_0$), and fresh credit injection into the corporate belt to test real-activity saturation (Phenomenon 3) and capital spillover into outer risk-asset markets (Phenomenon 2). In \textbf{Phase 2 ($1.40 \le t \le 7.0\text{ yr}$: monetary tightening and slowdown)}, we switch at $t = 1.40\text{ yr}$ to a rate hike ($i_{\text{eff}} = 5.45\%$), reduced commercial turnover ($\ell_t = 0.85\,\ell_0$), and lower market risk tolerance (ambient temperature $T_{\text{env}} = 0.85\,T_0$) to test whether retreating outer funds accelerate into supersonic infall and spontaneously form a wall-free accretion shock (a liquidity crisis, Phenomenon 4).
\end{itemize}
\begin{table}[htbp]
\caption{Baseline parameters and input scenario settings for the 1D axisymmetric rotating economic disk simulations (representative $r_s = 3.60\,r_0$)}
\label{tab:2}
\centering
\begin{tabular}{@{} >{\raggedright\arraybackslash}p{0.27\textwidth} >{\raggedright\arraybackslash}p{0.24\textwidth} >{\raggedright\arraybackslash}p{0.43\textwidth} @{}}
\hline
\textbf{Parameter / Input Scenario} & \textbf{Symbol \& Input Value} & \textbf{Calibration Basis and Model Timescales / Thresholds} \\
\hline
Initial equilibrium / baseline screening & $r_{\text{eq},0} = 1.80\,r_0,\ r_s = 3.60\,r_0$ & Placed inside corporate belt; $\xi_0 = r_{\text{eq},0}/r_s = 0.50$ ($r_s \in [\infty, 2.40\,r_0]$ compared in Appendix B) \\
Potential coupling / initial angular momentum & $\alpha = 130.7\,r_0^3/\text{yr},\ \ell_0 = 3.34\,r_0^2/\text{yr}$ & Calibrated from $\kappa_0 = 0.94\text{ yr}^{-1}$ ($T_{\text{epi}} = 6.68\text{ yr}$, $T_{\text{orb}} = 6.10\text{ yr}$ via Eq. (21)) and Eq. (20) \\
Baseline temperature / index / relaxation & $T_0 = (0.195\,r_0/\text{yr})^2,\ \gamma = 5/3$ & Cold rotationally supported ring ($c_{T0} = 0.195\,r_0/\text{yr},\ c_{s0} \approx 0.252\,r_0/\text{yr}$); lags $\tau_\eta = 0.45\text{ yr},\ \tau_{\text{th}} = 0.65\text{ yr}$ \\
Normal effective borrowing rate (\& thresholds) & $i_{\text{eff},0} = 5.20\%$ & Mechanical critical rate $i_{\text{eff,crit}}(\ell_0) = 2.82\%$ (Eq. (22)); isothermal O--X merger rate $i_{\text{eff,OX}}(\ell_0) = 3.10\%$ \\
\textbf{Run A (Tranquil single investment impulse)} & $i_{\text{eff}} = 5.20\%$ constant ($0 \le t \le 26\text{ yr}$) & Gaussian outward initial velocity (peak $+0.12\,c_{s0}$, width $0.35\,r_0$) at $t = 0$ testing Phenomenon 1 \\
\textbf{Run B Phase 1 (Monetary easing \& credit supply)} & $0 \le t < 1.40\text{ yr}: i_{\text{eff}} = 3.85\%,\ \ell_t = 1.04\,\ell_0,\ T_{\text{env}} = 1.05\,T_0$ & Rate cut + $+4\%$ turnover rise (where $i_{\text{eff,OX}} = 3.35\%,\ i_{\text{eff,crit}} = 3.05\%$) + credit injection (Phenomena 2 \& 3) \\
\textbf{Run B Phase 2 (Monetary tightening \& slowdown)} & $1.40 \le t \le 7.0\text{ yr}: i_{\text{eff}} = 5.45\%,\ \ell_t = 0.85\,\ell_0,\ T_{\text{env}} = 0.85\,T_0$ & Rate hike + $-15\%$ turnover drop + lower ambient temperature $T_{\text{env}} = 0.85\,T_0$ (input testing Phenomenon 4) \\
\hline
\end{tabular}
\end{table}
\subsection{Representative Simulation Results: Damped Ring Oscillations, Outward Ring Shift and Transonic Expansion, and Supersonic-to-Subsonic Accretion Shock (Figure 3)}
Figure 3 shows the baseline ($r_s = 3.60\,r_0$, Table 2) time-dependent results for Run A (Figure 3a) and Run B (Figures 3b--3d), where $\Delta Y(t)/Y_0 \equiv [Y(t) - Y_0]/Y_0$ measures fractional changes in the real transaction activity index from initial stationary equilibrium $Y_0 \equiv Y(0)$ (Eq. (A3); grid-convergence diagnostics are tabulated in Appendix A, Table A1).

\begin{figure}[htbp]
\centering
\includegraphics[width=\textwidth]{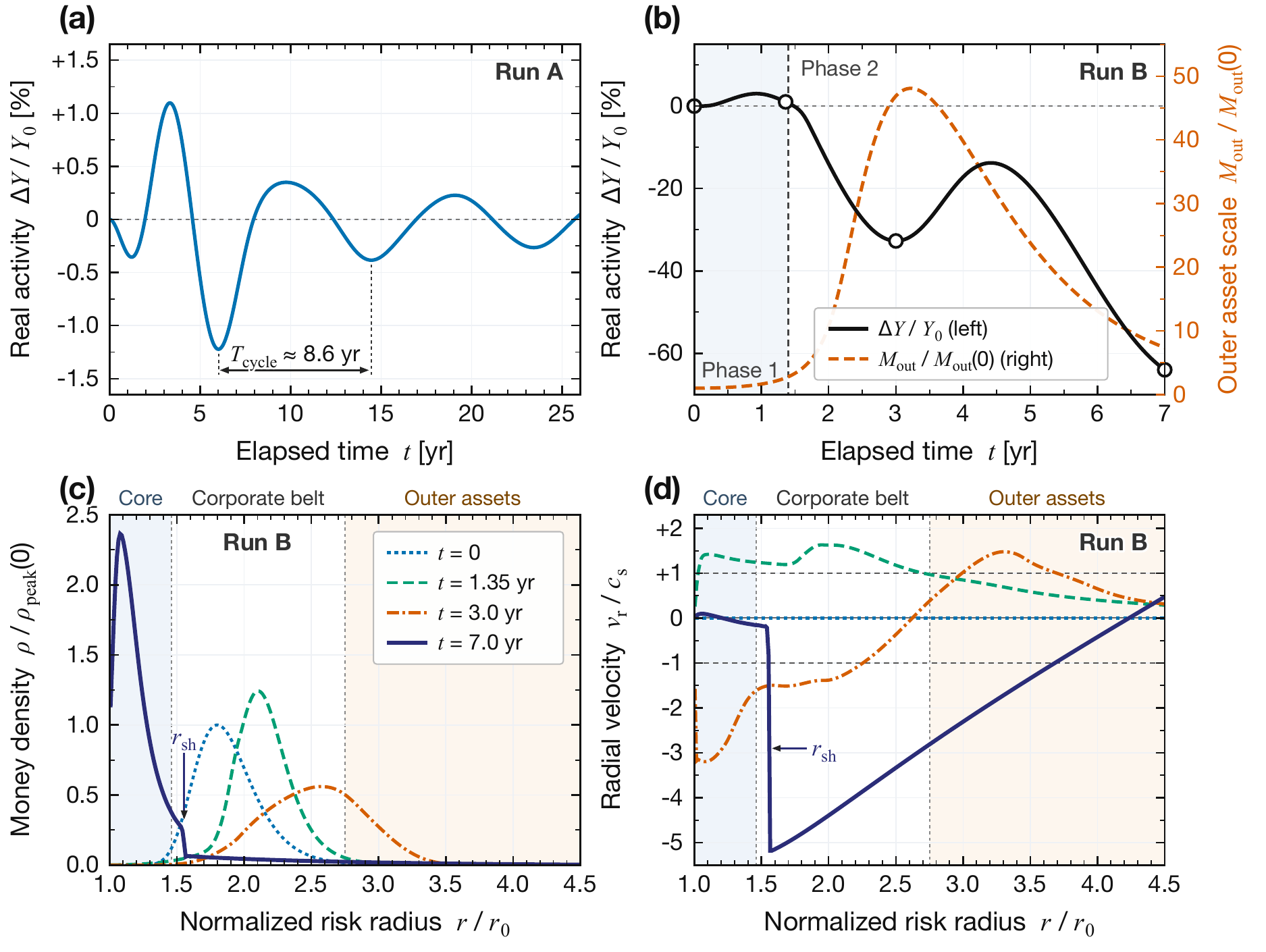}
\caption{Time-dependent 1D axisymmetric Euler simulations of Eq. (A1) (Appendix A; baseline $r_s = 3.60\,r_0$, Table 2; $Y_0 \equiv Y(0)$). \textbf{(a) Run A}: Fractional real-activity change $\Delta Y(t)/Y_0$ at constant $i_{\text{eff}} = 5.20\%$ after a single outward velocity impulse at $t = 0$ ($T_{\text{cycle}} \approx 8.6\text{ yr}$). \textbf{(b) Run B}: Evolution across Phase 1 ($0 \le t < 1.40\text{ yr}$, pale-blue shaded: easing) and Phase 2 ($1.40 \le t \le 7.0\text{ yr}$: tightening; vertical dashed switch line) of $\Delta Y(t)/Y_0$ (solid black, left axis) and outer risk-asset scale $M_{\text{out}}(t)/M_{\text{out}}(0)$ for $r/r_0 \ge 2.75$ (dashed vermilion, right axis); white circles mark the four snapshot times plotted in (c) and (d). \textbf{(c) Run B normalized active money density $\rho(r,t)/\rho_{\text{peak}}(0)$} and \textbf{(d) normalized radial velocity $v_r(r,t)/c_s(r,t)$} across the inner view $1.0 \le r/r_0 \le 4.5$ (shaded bands and vertical dotted lines mark the banking core, corporate belt, and outer assets) at $t = 0$ (blue dotted), $1.35\text{ yr}$ (bluish-green dashed), $3.0\text{ yr}$ (vermilion dash-dotted), and $7.0\text{ yr}$ (dark-navy solid, with the accretion shock marked at $r_{\text{sh}} \approx 1.55\,r_0$; horizontal dashed lines at $\pm 1$ in (d) indicate sonic lines $|v_r| = c_s$).}
\label{fig:3}
\end{figure}
\begin{enumerate}
\item \textbf{Damped response of tranquil ring eigenmodes (Run A, Figure 3a)}: Under constant $i_{\text{eff},0} = 5.20\%$, the single outward velocity impulse excites confined ring oscillations of amplitude $[-1.2\%, +1.1\%]$. Measured from downward zero-crossings of the mass-weighted radial center-of-mass velocity $v_{\text{cm}}(t) \equiv \int r\rho v_r\,dr / \int r\rho\,dr$ (outer turning points of the ring centroid), the nonlinear oscillation period is \textbf{$T_{\text{cycle}} \approx 8.6\text{ yr}$}. At $\xi_0 = 0.50$, Eq. (21) lengthens the zero-pressure epicyclic period from $T_{\text{orb}} = 6.10\text{ yr}$ to $T_{\text{epi}} = 6.68\text{ yr}$, while finite ring thickness sampling the gentler outer potential slope stretches the fundamental adiabatic linear period of Eq. (16) (on $r_{\text{ring}} \in [2.8, 3.5]\,r_0$, enclosing $>99\%$ of funds) to $7.7\text{--}8.6\text{ yr}$ and the nonlinear period to $\approx 8.6\text{ yr}$---comparable to the $\sim 38$-quarter ($\approx 9.5\text{ yr}$) local spectral peak reported by Beaudry et al. \cite{ref01}. Even without exogenous friction or thermal relaxation, the amplitude decays over $\sim 3$ cycles because radius-dependent local periods in the asymmetric anharmonic well progressively dephase ring segments and higher modes (\textbf{radial phase mixing}), alongside acoustic dispersion into the tenuous outer tail.
\item \textbf{Outward ring shift, transonic expansion, and barrier-collapse thresholds (Run B Phase 1 to inertial peak, Figures 3b--3d)}: During Phase 1 easing (Table 2), the equilibrium radius of Eq. (20) shifts from $1.80\,r_0$ to \textbf{$r_{\text{eq}} = 3.00\,r_0$}, past the outer edge ($2.75\,r_0$) of the corporate belt. Because $i_{\text{eff}} = 3.85\% > i_{\text{eff,OX}} = 3.35\% > i_{\text{eff,crit}} = 3.05\%$ at $r_s = 3.60\,r_0$ still leaves a distant sonic saddle ($r_X = 7.64\,r_0$) and Roche hill ($r_{\text{hill}} = 9.82\,r_0$), the asset surge in Figure 3 is driven by \textbf{outward displacement of the equilibrium ring and transonic expansion across $r = 2.75\,r_0$} ($v_r/c_s > +1$ at $t = 1.35\text{ yr}$, Figure 3d) together with credit injection. As $\eta_*(r)$ drops sharply for $r \ge 2.75\,r_0$ (Eq. (A2)), real corporate activity plateaus at \textbf{$+3.0\%$} (Figure 3b, left axis), whereas outer risk-asset funds ($r \ge 2.75\,r_0$; right axis and $t = 3.0\text{ yr}$ in Figure 3c) continue expanding inertially until $t \approx 3.2\text{--}3.3\text{ yr}$, reaching \textbf{$\approx 48\times$} their initial level (from $0.92\%$ to \textbf{$\approx 34\%$} of active disk money). Deeper easing or boom overheating ($\ell_t, c_T \uparrow$) pushing $i_{\text{eff}}$ below the \textbf{thermal sonic-barrier threshold $i_{\text{eff,OX}}$ (Eqs. (15) and (18); Figure 1b)} or \textbf{mechanical Roche threshold $i_{\text{eff,crit}}(r_s)$ (Eq. (22))} annihilates the confining valley via a saddle-node bifurcation, triggering unrestrained \textbf{barrier-collapse outflow} (realized at $r_s = 2.40\,r_0$ in Appendix B, Table B1).
\item \textbf{Post-tightening supersonic infall, propagating accretion shock, and Rankine--Hugoniot jump (Run B Phase 2, Figures 3b--3d)}: After Phase 2 tightening at $t = 1.40\text{ yr}$ shifts the equilibrium radius inward ($r_{\text{eq}} \approx 1.18\,r_0$), flow reverses across $r < 2.5\,r_0$ by $t = 3.0\text{ yr}$ and outer funds accelerate into supersonic infall ($v_r/c_s < -1$, Figure 3d). Back-pressure from the inner centrifugal barrier and permeable \textbf{subsonic accretion-sink boundary} at $r = r_0$ ($|\mathcal{M}_r(r_0)| \le 0.25$)---without any rigid wall---initiates an accretion shock near $r_0$ around $t \approx 3.1\text{ yr}$ that detaches around $t \approx 4.4\text{ yr}$ and propagates outward at \textbf{$V_{\text{sh}} \approx +0.24\,r_0/\text{yr}$} to \textbf{$r_{\text{sh}} \approx 1.55\,r_0$} ($1.56\,r_0$ at $N_r = 2000$) at $t = 7.0\text{ yr}$ (Figures 3c and 3d), absorbing \textbf{$\approx 85\%$} of total money into the banking region and central reservoir and contracting real activity by \textbf{$64\%$} (\textbf{$-64\%$} without policy re-injection). Transforming the immediate pre- and post-shock disk-frame ratios $v_1/c_{s1} \approx -5.2 \to v_2/c_{s2} \approx -0.18$ into the shock rest frame ($w_i = |v_{r,i} - V_{\text{sh}}|$) gives relative Mach numbers \textbf{$\mathcal{M}_{1,\text{rel}} \approx 6.2 \to \mathcal{M}_{2,\text{rel}} \approx 0.48$}, matching adiabatic Rankine--Hugoniot theory ($\mathcal{M}_{2,\text{RH}}(6.2) \approx 0.47$, $p_2/p_1 \approx 48$, $\chi_{\text{RH}} \approx 3.7$ from Eqs. (10) and (24) for $\gamma = 5/3$; numerical sampling across $\pm 0.024\,r_0$ yields $p_2/p_1 \approx 52$ and $\chi \approx 4.3$, including post-shock stratification and $\tau_{\text{th}}$ cooling).
\end{enumerate}
\subsection{Predicting Where and How Severely Crises Strike in the $(r/r_0, \mathcal{M}_r)$ Phase Plane: From Localized Asset Corrections to Interbank Freezes (Spatial Structure of Phenomenon 4, Figure 4)}
To explain why monetary tightenings or boom reversals range from soft landings and localized asset-market sell-offs to corporate credit crunches and systemic interbank freezes (\textbf{Phenomenon 4} in Section 1)---spatial distinctions inaccessible to one-zone models (Table 3)---we complement the single time-dependent Run B trajectory of Figure 3d by analyzing steady adiabatic inward accretion of warm post-boom funds in the radial Mach phase plane $(r/r_0, \mathcal{M}_r)$.

In an axisymmetric rotating disk ($\partial/\partial\phi = 0$), a standing shock forms along a circle $r = r_{\text{sh}}$, so \textbf{only the radial velocity $v_r$ is normal to the shock front} while azimuthal rotation $v_\phi = \ell_{\text{in}}/r$ is tangential; as a standard property of oblique shocks, $v_\phi$ remains strictly continuous across $r = r_{\text{sh}}$ ($v_{\phi,2} = v_{\phi,1} = \ell_{\text{in}}/r_{\text{sh}}$) even when $v_\phi > c_s$, and \textbf{only the normal radial Mach number $\mathcal{M}_r = |v_r|/c_s$ jumps discontinuously}. Along steady adiabatic ($p = K\rho^\gamma,\ \gamma > 1$) inward streamlines, mass flux $\dot{M} = 2\pi r\rho|v_r|$, specific angular momentum $\ell_{\text{in}} = r v_\phi$, and stagnation enthalpy $B_0 = \bigl(\frac{1}{2}\mathcal{M}_r^2 + \frac{1}{\gamma-1}\bigr)c_s^2 + \Phi_{\text{eff}}(r)$ are conserved (normalizing by the reference sound speed $c_{s,\text{in}}$ of warm retreating outer-market funds---distinct from the cold tranquil ring values $c_{s0}, \ell_0$ of Table 2---with representative inflow values $\ell_{\text{in}}/(c_{s,\text{in}} r_0) = 2.65$ and $B_0/c_{s,\text{in}}^2 = 0.48$). Eliminating $c_s^2$ via continuity links radius $r$ and $\mathcal{M}_r \ge 0$ (with constant $C(K) \propto K^{\frac{2}{\gamma+1}}\dot{M}^{\frac{2(\gamma-1)}{\gamma+1}}$):

\begin{equation}\label{eq:23}
\frac{\frac{1}{2}\mathcal{M}_r^2 + \frac{1}{\gamma - 1}}{\mathcal{M}_r^{\frac{2(\gamma-1)}{\gamma+1}}} = \frac{\bigl[B_0 - \Phi_{\text{eff}}(r)\bigr]\,r^{\frac{2(\gamma-1)}{\gamma+1}}}{C(K)}.
\end{equation}
The left-hand side of Eq. (23) attains its minimum along \textbf{$\mathcal{M}_r = 1$}. Across a standing shock at $r = r_{\text{sh}}$, entropy growth ($K_2 > K_1$) produces a \textbf{vertical downward jump across $\mathcal{M}_r = 1$} from the upstream supersonic branch $\mathcal{M}_1(r) > 1$ onto the adiabatic Rankine--Hugoniot conjugate subsonic branch $\mathcal{M}_{2,\text{RH}}(r)$ (the adiabatic counterpart of isothermal jump Eq. A8 in \cite{ref39}):

\begin{equation}\label{eq:24}
\begin{aligned}
v_{\phi,2} &= v_{\phi,1} = \frac{\ell_{\text{in}}}{r_{\text{sh}}}, \\
\mathcal{M}_{2,\text{RH}}(\mathcal{M}_1) &= \sqrt{\frac{(\gamma - 1)\mathcal{M}_1^2 + 2}{2\gamma\mathcal{M}_1^2 - (\gamma - 1)}} < 1, \\
F_{\text{pot}} &\equiv \frac{\alpha i_{\text{eff}}}{c_{s,\text{in}}^2 r_0}.
\end{aligned}
\end{equation}
Here $F_{\text{pot}}$ is the dimensionless central borrowing-potential depth relative to $c_{s,\text{in}}^2$ (governing the sonic-cusp threshold $F_{\text{cusp}}$ analogously to the critical spiral-forcing threshold in Fig. 9 of \cite{ref39}), and intersection of $\mathcal{M}_{2,\text{RH}}(r)$ with the inner subsonic drainage branch ($\mathcal{M}_r(r_0) = \mathcal{M}_{\text{core}} < 1$) uniquely determines $r_{\text{sh}}$ (Figure 4).

\begin{figure}[htbp]
\centering
\includegraphics[width=\textwidth]{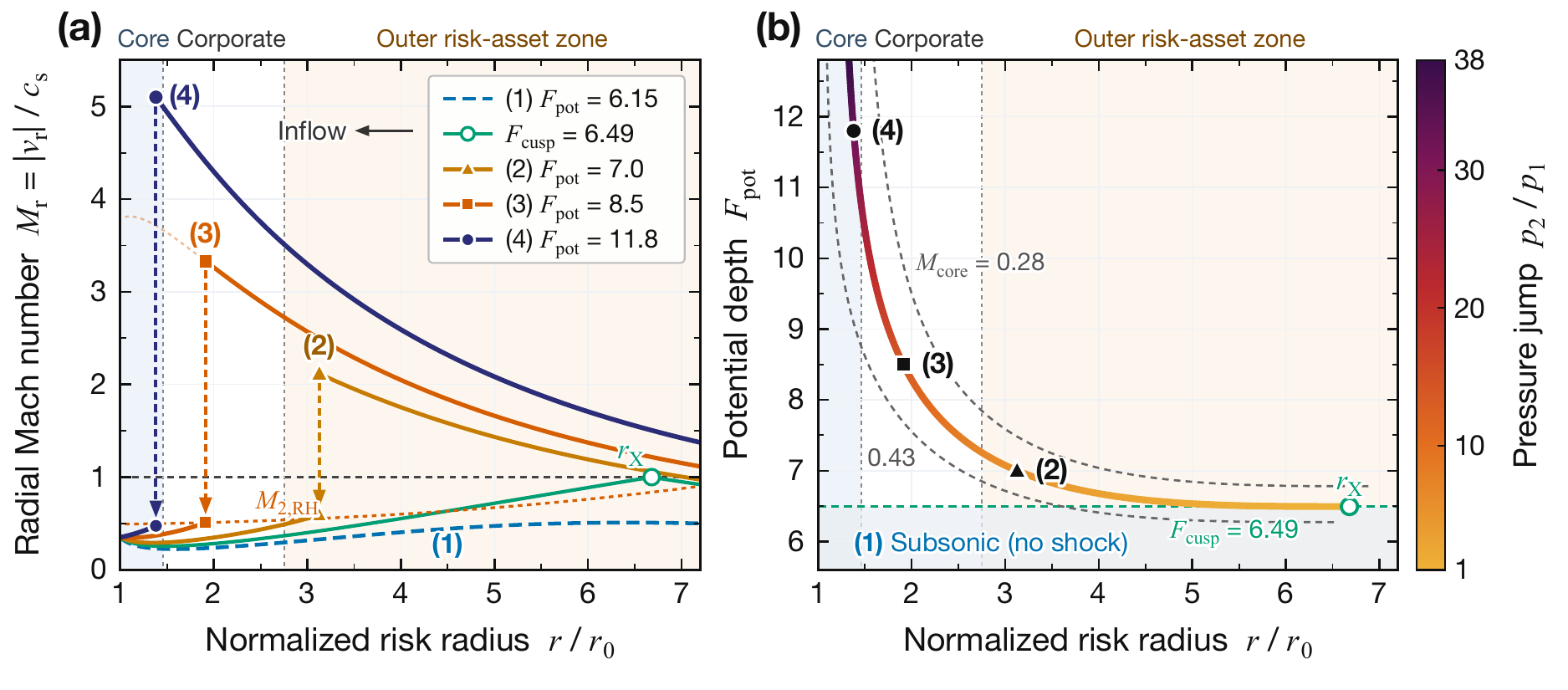}
\caption{Steady adiabatic inward accretion ($v_r < 0$, right to left) and standing-shock phase diagram under Eq. (19) ($\gamma = 5/3,\ r_s = 3.60\,r_0,\ \ell_{\text{in}}/(c_{s,\text{in}}r_0) = 2.65,\ B_0/c_{s,\text{in}}^2 = 0.48$, baseline core drainage $\mathcal{M}_{\text{core}} = 0.35$; shaded bands and vertical dotted lines mark the banking core, corporate belt, and outer risk-asset zone). \textbf{(a) Radial Mach phase plane $(r/r_0, \mathcal{M}_r = |v_r|/c_s)$}: Globally subsonic inflow \textbf{(1)} ($F_{\text{pot}} = 6.15 < F_{\text{cusp}}$, dashed blue), sonic-cusp onset $F_{\text{cusp}} \approx 6.49$ at $r_X \approx 6.68\,r_0$ (open bluish-green circle), and vertical Rankine--Hugoniot jumps across $\mathcal{M}_r = 1$ (horizontal dashed line) onto the conjugate subsonic branch $\mathcal{M}_{2,\text{RH}}(r)$ (vermilion dotted curve, shown for $F_{\text{pot}} = 8.5$ with faint unshocked continuation at $r < r_{\text{sh}}$) for \textbf{(2)} outer asset shock ($\blacktriangle$: $F_{\text{pot}} = 7.0,\ r_{\text{sh}} = 3.13\,r_0$), \textbf{(3)} corporate-belt shock ($\blacksquare$: $F_{\text{pot}} = 8.5,\ r_{\text{sh}} = 1.91\,r_0$), and \textbf{(4)} bank-core shock ($\bullet$: $F_{\text{pot}} = 11.8,\ r_{\text{sh}} = 1.38\,r_0$). \textbf{(b) Standing-shock locus $r = r_{\text{sh}}(F_{\text{pot}})$} colored by the static pressure jump $p_2/p_1$ (colorbar at right; thin gray dashed loci show $\mathcal{M}_{\text{core}} = 0.28, 0.43$; horizontal bluish-green dashed line marks $F_{\text{cusp}} \approx 6.49$).}
\label{fig:4}
\end{figure}
Along the baseline $\mathcal{M}_{\text{core}} = 0.35$ locus in Figure 4, post-tightening inward flows separate into \textbf{four steady regimes (labeled (1)--(4))} according to $F_{\text{pot}}$:

\begin{enumerate}
\item \textbf{Globally subsonic inflow --- soft landing (Figure 4 (1): $F_{\text{pot}} < F_{\text{cusp}} \approx 6.49$, dashed blue / bottom gray zone)}: Moderate tightening under healthy credit buffers ($c_{s,\text{in}}^2$ high) keeps $\mathcal{M}_r < 1$ everywhere, allowing price feedback to guide smooth portfolio reallocation without a shock discontinuity.
\item \textbf{Outer risk-asset shock --- localized asset-market correction (Figure 4 (2): $6.49 < F_{\text{pot}} < 7.26,\ r_{\text{sh}} \ge 2.75\,r_0,\ p_2/p_1 < 6.8$, amber $\blacktriangle$)}: Slightly above $F_{\text{cusp}}$, shock deceleration completes inside the outer asset zone (e.g. $r_{\text{sh}} = 3.13\,r_0,\ p_2/p_1 \approx 5.3$ at $F_{\text{pot}} = 7.0$), representing a \textbf{localized asset-market sell-off} that spares real production and interbank settlement (qualitatively analogous to the 2000--2001 IT-equity crash).
\item \textbf{Real corporate production-belt shock --- corporate credit crunch (Figure 4 (3): $7.26 \le F_{\text{pot}} < 10.79,\ 1.46\,r_0 \le r_{\text{sh}} < 2.75\,r_0,\ p_2/p_1 \approx 6.8\text{--}26.4$, vermilion $\blacksquare$)}: Under stronger tightening with preserved commercial turnover $\ell_{\text{in}}$, centrifugal support arrests supersonic infall \textbf{inside the corporate belt} (e.g. $r_{\text{sh}} = 1.91\,r_0,\ \mathcal{M}_1 = 3.33 \to \mathcal{M}_2 = 0.51,\ p_2/p_1 \approx 13.6$ at $F_{\text{pot}} = 8.5$), representing a \textbf{corporate bond/CP credit crunch} ahead of banking-system paralysis.
\item \textbf{Inner banking-region (bank-core) shock --- systemic interbank freeze (Figure 4 (4): $F_{\text{pot}} \ge 10.79,\ r_0 < r_{\text{sh}} < 1.46\,r_0,\ p_2/p_1 \ge 26.4$, dark-navy $\bullet$)}: Aggressive rate hikes ($i_{\text{eff}} \uparrow$) combined with intermediary capital impairment and collapsing risk tolerance ($c_{s,\text{in}}^2 \downarrow \implies F_{\text{pot}} \uparrow$) drive the shock into the \textbf{inner banking region} (e.g. $r_{\text{sh}} = 1.38\,r_0,\ p_2/p_1 \approx 32.3$ at $F_{\text{pot}} = 11.8$), representing a \textbf{systemic interbank money-market freeze} with tens-fold funding-spread spikes (as in autumn 2008; screening sensitivity and non-stationary Run B counterparts are compared in Appendix B, Table B1).
\end{enumerate}
Because $F_{\text{pot}} = \alpha i_{\text{eff}} / (c_{s,\text{in}}^2 r_0)$ in Eq. (24) measures the ratio of \textbf{inward borrowing-rate pull ($\alpha i_{\text{eff}}$)} to \textbf{the squared price-adjustment sound speed ($c_{s,\text{in}}^2 = \gamma T_{\text{in}}$, risk tolerance and credit-bearing buffer)} of retreating funds, this single dimensionless parameter simultaneously predicts \textbf{which economic sector a liquidity crisis strikes ($r_{\text{sh}}$) and by what factor short-term funding stress jumps ($p_2/p_1$, Figure 4b)}.

\section{Discussion}
\subsection{Comparison with Existing Theories and Novelty of the Present Model}
Table 3 compares the modeling assumptions and scope of CEHD against representative frameworks in macroeconomics and econophysics (conceptual comparisons rather than formal mathematical reductions from CEHD).

\begin{table}[htbp]
\caption{Conceptual comparison of modeling assumptions and scope between CEHD and selected frameworks}
\label{tab:3}
\centering
\begin{tabular}{@{} >{\raggedright\arraybackslash}p{0.22\textwidth} >{\raggedright\arraybackslash}p{0.36\textwidth} >{\raggedright\arraybackslash}p{0.36\textwidth} @{}}
\hline
\textbf{Existing Framework} & \textbf{Modeling Assumptions / Counterpart Relative to CEHD} & \textbf{Phenomena Outside That Approximation or Scope} \\
\hline
\textbf{Mainstream linearized DSGE} \cite{ref03,ref04,ref05} & One-zone linear perturbations driven by exogenous shocks (analogous to small subsonic modes near $r_{\text{eq}}$; intertemporal optimization not derived) & Asset bubbles under stable CPI; low-rate capital outflow; supersonic flight to liquidity and interbank freezes \\
\textbf{Nonlinear aggregate debt ODEs (Minsky--Keen)} \cite{ref08,ref09,ref10} & One-zone (0D) nonlinear debt--investment ODEs without a spatial risk coordinate (speculative borrowing in \cite{ref10}, without spatial decomposition) & Spatial separation of consumer vs. asset prices; capacity-choked inflation transition; sectoral location of crises (asset, corporate, or bank core) \\
\textbf{Prior hydraulic, kinetic, wave, and fluid models} \cite{ref11,ref12,ref13,ref14,ref15,ref16,ref29,ref32} & Hydrostatic/hydraulic \cite{ref11,ref12}, order-book \cite{ref29}, incompressible Navier--Stokes \cite{ref14,ref15}, risk-rating linear waves \cite{ref13}, or wealth/propensity models \cite{ref16,ref32}; no bank-centered potential with rotational circulation & Calm-period capital retention in real industry; pressure-elongated business cycles ($> T_{\text{orb}}$); transonic bubble thresholds and accretion-shock freezes \\
\textbf{Equilibrium Thermal Macroeconomics} \cite{ref17,ref45} & Quasi-static equilibrium exchange constrained by axiomatic entropy and monetary temperature $T_{\text{TM}}$ (mapping to CEHD's $T$ unestablished) & Non-equilibrium risk-space transport, production-ring radial eigenmodes, transonic outflows, and shock-driven market freezes \\
\hline
\end{tabular}
\end{table}
Relative to prior work, the \textbf{theoretical novelty of CEHD} for both economists and physicists can be summarized in three clear advances:

\begin{enumerate}
\item \textbf{Circulating money with finite sound speed $c_s$ (price-adjustment speed) and local price defined by $P \equiv \rho/\eta$ (Section 2)}:
For economists, encoding the finite propagation speed of capital-backed arbitrage as a hydrodynamic sound speed $c_s$ (Eq. (5)) separates \textbf{arbitrage-stabilized subsonic markets ($\mathcal{M}_r < 1$)} from \textbf{runaway supersonic flows ($\mathcal{M}_r > 1$)}---speculative rushes or panic flights that outpace price feedback---within a single set of conservation laws. Defining the \textbf{local price level $P \equiv \rho/\eta$} (Eq. (3)) as the ratio of active money density $\rho$ to short-run saturating real supply capacity $\eta$ (Eq. (2)) spatially separates real-output saturation and consumer inflation in the corporate belt (when sonic choking coincides with capacity saturation) from asset-price surges in low-$\eta_*$ outer markets. In our single-fluid axisymmetric model with one radial velocity $v_r(r,t)$ at each radius $r$, easing-phase outward transonic expansion ($v_r > 0$) and tightening-phase inward transonic accretion ($v_r < 0$, forming an accretion shock downstream) occur in alternating temporal phases (Run B in Figure 3). Empirically, international finance distinguishes nonresident and resident gross capital inflows and outflows (which expand jointly in booms and both retrench on average in crises \cite{ref46,ref47}), and domestic banking retrenchment can coexist with continued risk-taking by speculative cohorts; extending CEHD to non-axisymmetric azimuthal sectors \cite{ref38,ref39} or two-layer risk-tolerance temperatures $T$---motivated by Compton-heated thermal winds driven outward from the surface of astrophysical accretion disks \cite{ref48} above a cold equatorial accretion inflow---could describe simultaneous inward retrenchment and outward speculative investment across distinct cohorts\footnote{\textbf{Gross capital inflows and outflows} distinguish nonresident and resident transactions, which both tend to retrench in crises \cite{ref46,ref47}. Because our 1D axisymmetric single-fluid model assigns a single velocity $v_r(r,t)$ to each $(r,t)$, representing simultaneous counter-streaming flows at the same radius $r$ requires a \textbf{two-fluid (multi-cohort) formulation}, a \textbf{non-axisymmetric 2D $(r,\phi)$ disk}, or a \textbf{vertically stratified two-layer / 3D $(r,\phi,z)$ model}.}.
\item \textbf{An attractive central borrowing-rate potential anchored at the banking sector and finite credit-monitoring screening length $r_s$ (Sections 3.1 and 4.1; Appendix B)}:
Prior econophysics statistical-mechanical \cite{ref32}, wave \cite{ref13}, and kinetic \cite{ref16} models lacked an attractive central potential representing periodic debt-service payments pulling funds back toward the banking sector ($r_0$). Here we showed first that even a minimal inverse-distance potential without an extra length-scale parameter ($r_s \to \infty$, Eq. (13)) generates the universal O--X transonic topology (Figure 1) and all three macroeconomic regimes, and second that incorporating the finite screening length $r_s$ of direct bank credit monitoring in distant speculative markets (Yukawa-screened potential Eq. (19); Appendix B, Table B1) quantitatively governs cycle-period elongation, realistic interest-rate thresholds for outer asset bubbles, and inward shock penetration.
\item \textbf{Rotating disk dynamics representing closed-loop commercial circulation as specific angular momentum $\ell = r v_\phi$ (Sections 3 and 4)}:
Introducing inter-firm commercial circulation $v_\phi = \ell/r$ (Eq. (12)) orthogonal to radial lending flow $v_r$ provides outward centrifugal support $+\ell^2/r^3$ that retains working capital in real corporate production during calm, low-temperature periods. From this single rotating-disk geometry emerge (a) \textbf{a mechanical interpretation of medium-term business cycles as radial epicyclic oscillations stretched beyond firm-level capital turnover by portfolio-diversification pressure} (Eqs. (16), (17), and (21); Figure 2), (b) \textbf{a unified dimensionless bifurcation criterion encompassing both low-interest-rate and boom-driven asset bubbles} (Eqs. (18) and (22); Figure 1), and (c) \textbf{a four-regime classification predicting from $F_{\text{pot}} = \alpha i_{\text{eff}}/(c_{s,\text{in}}^2 r_0)$ whether tightening results in a soft landing, a localized asset-market correction, a corporate credit crunch, or a systemic interbank freeze} (Eq. (24); Figure 4).
\end{enumerate}
\subsection{Representation and Required Extensions for Stagflation and Hyperinflation (Table 4)}
Using the local price level $P \equiv \rho/\eta$ (Eq. (3)) and real transaction flux $j_{Y,\phi} = \eta\ell/r$ (Eq. (4)), we clarify how \textbf{stagflation} and \textbf{hyperinflation} relate to the present closure (Table 4).

\begin{enumerate}
\item \textbf{Stagflation (adverse supply-ceiling shock $\eta_* \downarrow$ and policy tightening dilemma)}: Resource price spikes or supply-chain disruptions (such as the 1970s oil crises or 2022 supply bottlenecks) correspond to an abrupt drop in physical supply ceiling $\eta_*(r)$ and turnover $\ell$, raising $P = \rho/\eta$ via the shrinking denominator while contracting $Y \propto \int \eta v_\phi\,dr$ and lowering $\dot{Y}_{\max} \propto \eta_* c_s$; aggressive rate hikes ($i_{\text{eff}} \uparrow$) while $\ell$ is depressed sharply contract $\ell^2/(\alpha i_{\text{eff}})$ in Eqs. (15) and (20), pulling $r_{\text{eq}}$ toward the core in a severe recession (a Volcker-shock-type policy dilemma).
\item \textbf{Hyperinflation (thermal blow-off and mechanisms required for real-balance collapse)}: Persistent deficit monetization---a strong money source $q_\rho \gg 0$ near the inner boundary in Eq. (1)---driving $c_s^2 = \gamma T \gg |\Phi(r_0; i_{\text{eff}})|$ destroys potential confinement and launches an outward supersonic escape wind away from $r \approx r_0$. Crucially, Cagan \cite{ref49} established across seven European hyperinflations (1920s--1940s) that \textbf{aggregate real money balances $M/P$ decline substantially} (the price-to-money ratio $P/M$ rises) as adaptive inflation expectations escalate (later episodes outside \cite{ref49}'s sample, such as Zimbabwe, exhibit related flight from currency). Under CEHD's own local correspondence Eq. (3), local real money-balance density equals $\rho/P \equiv \eta$ identically; with fixed $\eta_*(\boldsymbol{r})$ in Eq. (2), rising $\rho$ drives $\eta$ monotonically toward $\eta_*$ rather than zero (and flow speed $|\boldsymbol{v}|$ cancels out of $P = \rho/\eta$). Reproducing a Cagan-type collapse in local real balances ($P/\rho = 1/\eta \uparrow\uparrow$) within CEHD therefore requires combining (a) \textbf{spatial flight of funds into outer tangible/foreign-asset zones where $\eta_*(r) \ll \eta_{*,0}$} with (b) \textbf{an extended constitutive closure $\eta_*(\boldsymbol{r}, T) \downarrow$ in which extreme temperature (price uncertainty) disrupts long-term contracts and erodes real supply capacity itself}.
\end{enumerate}
\begin{table}[htbp]
\caption{Classification of inflation, bubble, and crisis regimes in Compressible Econohydrodynamics (CEHD)}
\label{tab:4}
\centering
\begin{tabular}{@{} >{\raggedright\arraybackslash}p{0.21\textwidth} >{\raggedright\arraybackslash}p{0.39\textwidth} >{\raggedright\arraybackslash}p{0.34\textwidth} @{}}
\hline
\textbf{Macroeconomic Regime} & \textbf{Governing Mechanism in CEHD (and Required Extensions)} & \textbf{Behavior of Real Activity $Y$ and Price $P = \rho/\eta$} \\
\hline
\textbf{Demand-pull inflation} & Sonic choking ($\mathcal{M}_r = 1$) at fixed ceiling $\eta \to \eta_*$ and turnover $\ell$ with upstream compression $\rho \uparrow$ & $Y \to Y_{\max}$ (saturates); consumer price $P = \rho/\eta_* \uparrow$ \\
\textbf{Asset bubble (stable CPI)} & Subsonic real belt ($r \sim r_{\text{eq}}$) with outward ring shift / barrier loss (Eqs. (18), (22)) into low-$\eta_*$ zone & Consumer price $P$ stable \cite{ref02}; outer asset price $P(r \gg r_{\text{eq}}) \uparrow\uparrow$ \\
\textbf{Stagflation} & Supply shock shrinking real-belt \textbf{ceiling $\eta_* \downarrow$ (and $\ell \downarrow$)}, lowering choking throughput & $Y \downarrow$ (contraction) and consumer price $P = \rho/\eta \uparrow$ jointly \\
\textbf{Hyperinflation} & Persistent source $q_\rho \gg 0$ (Eq. (1)) and \textbf{thermal blow-off $c_s^2 \gg \lvert\Phi(r_0)\rvert$} (spatial flight to low-$\eta_*$ assets + high-$T$ contract erosion $\eta_*(T)\downarrow$) & Aggregate $M/P \downarrow\downarrow$ \cite{ref49} (CEHD local $\rho/P = \eta \downarrow\downarrow$); $Y \downarrow\downarrow$; $P = \rho/\eta \uparrow\uparrow$ \\
\textbf{Financial crash \& stagnation (\S{}4.3, \S{}5.3)} & Supersonic infall \& accretion shock (corporate belt (3) / bank core (4)) + cooling condensation into hoarded phase $\rho_h$ & $Y \downarrow$; funding pressure $p_2/p_1 \uparrow\uparrow$; active $\rho \downarrow$ stalls $P$ \\
\hline
\end{tabular}
\end{table}
\subsection{Boundaries of the Present Model and Preview of the Non-Adiabatic Two-Phase Extension}
Furthermore, three important questions lie beyond this single-phase, quasi-adiabatic dynamical model:

\begin{enumerate}
\item \textbf{Non-local expectation shifts (central radiation-pressure analogy and kinetic derivation)}: Because fluid acoustic waves travel at the finite arbitrage sound speed $c_s$, local hydrodynamic conservation laws alone do not capture central-bank announcements (such as forward guidance) that propagate almost instantaneously across the entire economy and alter behavior at distant radii ahead of fluid advection. In astrophysical terms, such announcements are analogous to \textbf{radiation pressure (or radiative heating) from a central luminous source} (such as a central star or active galactic nucleus), where photons travel at the speed of light ($c \gg c_s$) and exert direct radiative forces on distant disk gas far ahead of hydrodynamic sound waves. Formulating this coupling between an informational radiation field and the CEHD fluid equations---alongside microscopic derivations from kinetic models \cite{ref16} or heterogeneous-agent mean-field games \cite{ref30,ref31}---is an important direction for future work.
\item \textbf{Empirical $(r, \phi)$ construction and stochastic spectral forcing}: Quantitative methods are needed to construct $(r, \phi)$ and $\eta_*(r)$ from flow-of-funds accounts, supplier--customer links \cite{ref40}, and inter-firm bank transfers \cite{ref41}; moreover, because free oscillations of the conservative ring are damped (Run A), continual stochastic excitation must be examined to test spectral shapes and peak widths against observed continuous spectra \cite{ref01,ref18}.
\item \textbf{Post-crisis stagnation, price-surge hysteresis, and non-adiabatic two-phase CEHD}: A single-phase gas re-expands immediately upon rate cuts and thus cannot explain prolonged stagnation near the effective lower bound despite unconventional liquidity injections (as in Japan since the late 1990s or advanced economies after 2008)\footnote{A \textbf{liquidity trap} constrains conventional rate policy near the effective lower bound (\textbf{quantitative easing [QE]} is an unconventional tool), while a \textbf{nonlinear Phillips curve} steepens at high utilization (low unemployment).}, abrupt post-stimulus price surges and counterclockwise utilization--price hysteresis (as in 2021--2022), or policy debates over positive inflation buffers \cite{ref02}.
\end{enumerate}
To address this third limitation, consider specifying net heat exchange in Eq. (6) as linear heating $\rho\Gamma$ (heating rate $\Gamma$ per unit mass) minus quadratic dissipation cooling $\rho^2\Lambda_0(T)$ (detailed phase diagrams and calibration are deferred to a companion study):

\begin{equation}\label{eq:25}
\dot{Q} = \rho\Gamma - \rho^2\Lambda_0(T).
\end{equation}
Assuming that two dissipation mechanisms operating at sufficiently separated temperature scales yield an intermediate temperature interval with logarithmic slope $0 < \beta(T) \equiv d\ln\Lambda_0/d\ln T < 1$, that interval is \textbf{isochorically stable ($\beta > 0$) but isobarically unstable ($\beta < 1$)}, producing \textbf{Field's thermal instability} \cite{ref50} in which effective compressibility along thermal equilibrium $\rho\Lambda_0(T) = \Gamma$ becomes negative in the conduction-free isobaric limit:

\begin{equation}\label{eq:26}
\begin{aligned}
0 < \frac{d\ln\Lambda_0}{d\ln T} &< 1 \\
\Longleftrightarrow \quad \left(\frac{\partial p}{\partial \rho}\right)_{\dot{Q}=0} &< 0.
\end{aligned}
\end{equation}
Physically, just as Field's thermal instability \cite{ref50} in a pioneering model of low-energy cosmic-ray-heated interstellar gas separates the medium under pressure balance into a warm diffuse phase and a cold dense phase \cite{ref51} (subsequently extended across interstellar physics to photoelectric dust heating and X-ray heating), Eq. (26) causes the equilibrium temperature $T$ plotted against heating rate $\Gamma$ at fixed pressure to form an \textbf{S-shaped thermal equilibrium curve} comprising a \textbf{warm gas branch}, an \textbf{unstable intermediate branch}, and a \textbf{cold, high-density condensed branch}. This S-curve is bounded by two fold turning points (saddle-node points corresponding to \textbf{spinodal points}---the stability limits at which a metastable branch ceases to exist---at critical heating rates $\Gamma_{\text{cond}} < \Gamma_{\text{evap}}$): \textbf{$\Gamma_{\text{cond}}$ (the lower critical condensation heating rate)} is the minimum heating rate sustaining the warm gas branch (below $\Gamma_{\text{cond}}$, the warm branch disappears and the fluid condenses onto the cold dense branch), whereas \textbf{$\Gamma_{\text{evap}}$ (the upper critical evaporation heating rate)} is the maximum heating rate up to which the cold dense branch persists (once condensed, the cold fluid does not jump back to the warm gas branch until $\Gamma > \Gamma_{\text{evap}}$). Mapping these physical properties onto macroeconomics yields three qualitative hypotheses:

\begin{enumerate}
\item \textbf{Two-phase separation and sub-threshold trapping of idle balances (prolonged stagnation and liquidity traps)}:
\begin{itemize}
\item \textbf{Physical behavior}: Once $\Gamma < \Gamma_{\text{cond}}$, part of the warm gas condenses into a cold, dense phase $\rho_h$; raising $\Gamma$ back into the intermediate bistable range $\Gamma_{\text{cond}} < \Gamma < \Gamma_{\text{evap}}$ leaves the cold branch locally stable, so $\rho_h$ does not evaporate back into the warm gas phase $\rho$.
\item \textbf{Economic counterpart}: Here $\Gamma$ represents the rate of fiscal, credit, and income heating supporting market risk tolerance. Falling below $\Gamma_{\text{cond}}$ after a financial crisis separates funds into \textbf{hoarded idle balances ($\rho_h$)} decoupled from goods transactions; moderate monetary easing or liquidity injections within $\Gamma_{\text{cond}} < \Gamma < \Gamma_{\text{evap}}$ merely accumulate idle reserves $\rho_h$ without restoring \textbf{active circulating money ($\rho$)}, prolonging stagnation in $P = \rho/\eta$ (a liquidity trap).
\end{itemize}
\item \textbf{Collective evaporation above the upper threshold and hysteresis (abrupt post-policy price surges)}:
\begin{itemize}
\item \textbf{Physical behavior}: Driving the heating rate above the upper critical threshold ($\Gamma > \Gamma_{\text{evap}}$) annihilates the cold condensed branch altogether, triggering a collective phase jump (evaporation) of accumulated $\rho_h$ back into the warm gas phase $\rho$ and generating hysteresis between upward and downward paths.
\item \textbf{Economic counterpart}: When large-scale fiscal outlays combined with monetary expansion push macroeconomic heating above $\Gamma_{\text{evap}}$, previously trapped idle balances $\rho_h$ rush collectively back into active circulation $\rho$ and collide with the short-run real supply ceiling $\eta_*$, producing an abrupt jump in the price level $P = \rho/\eta$ and a counterclockwise hysteresis loop in the utilization--price plane.
\end{itemize}
\item \textbf{Precautionary safety margin above the lower critical threshold $\Gamma_{\text{cond}}$ (implications for positive inflation-buffer debates)}:
\begin{itemize}
\item \textbf{Physical behavior}: Because $\Gamma_{\text{cond}} < \Gamma_{\text{evap}}$, crossing below $\Gamma_{\text{cond}}$ incurs an asymmetric hysteresis cost: recovering the warm gas phase requires heating far above $\Gamma_{\text{cond}}$ past $\Gamma_{\text{evap}}$.
\item \textbf{Economic counterpart}: Because falling into deflationary stagnation ($\Gamma < \Gamma_{\text{cond}}$) is costly to reverse whereas excessive heating risks outer bubble overflow (Section 3.3), normal macroeconomic operation faces an incentive to maintain a precautionary margin above $\Gamma_{\text{cond}}$ (translating this margin into a specific positive annual inflation-rate target $\pi = d\ln P/dt > 0$ requires an explicit money-growth calibration and welfare loss criterion).
\end{itemize}
\end{enumerate}
\section{Conclusions}
We have formulated \textbf{Compressible Econohydrodynamics (CEHD)} on a radial risk disk extending outward from the banking sector ($r = r_0$) to illiquid outer asset markets. The model rests on three minimal hypotheses: \textbf{(i) active circulating money behaves as a compressible fluid with a finite price-adjustment sound speed $c_s$, with local price level $P \equiv \rho/\eta$ defined relative to short-run saturating real supply capacity $\eta$; (ii) effective borrowing rates $i_{\text{eff}}$ act as an attractive central potential toward the banking sector; and (iii) firms' closed-loop commercial circulation carries rotational specific angular momentum $\ell = r v_\phi$}. Without exogenous periodic forcing or imposed regime switches, this low-dimensional conservation system accounts in a unified manner for the four macroeconomic phenomena (Phenomena 1--4) posed in Section 1:

\begin{enumerate}
\item \textbf{Medium-term business cycles as radial epicyclic oscillations (Phenomenon 1)}:
Centrifugal support from commercial circulation balances inward borrowing pull, retaining working capital in an equilibrium real-production ring at intermediate radii. Fundamental radial epicyclic oscillations of this ring are stretched beyond the single-loop firm turnover period $T_{\text{orb}}$ into the observed medium-term band ($T_{\text{cycle}} \approx 8.6\text{ yr}$ in our baseline configuration) by portfolio-diversification pressure ($c_T > 0$) and potential-well anharmonicity, lengthening further under low interest rates and shorter credit-monitoring screening length $r_s$ (Figures 2 and 3a; Table B1).
\item \textbf{Low-rate and boom-driven asset bubbles under stable consumer prices (Phenomenon 2)}:
Once $u = \alpha i_{\text{eff}}/(2 c_T \ell) < 1$, the interior potential valley (O-point) and outer sonic barrier (X-point) annihilate via a saddle-node bifurcation. Prolonged low interest rates ($i_{\text{eff}} \downarrow$) and surged commercial turnover or risk tolerance ($\ell, c_T \uparrow$) under normal policy rates thus form two pathways of the same transonic mechanism, driving liquidity into low-capacity outer asset markets while consumer prices in the subsonic production belt remain stable (Figures 1 and 3b--3d).
\item \textbf{Real-activity saturation and switch to consumer-price inflation (Phenomenon 3)}:
When radial flow reaches sonic choking ($\mathcal{M}_r = 1$) as real supply saturates at its short-run ceiling ($\eta \to \eta_*$), real transaction flux hits an upper bound and excess money compression converts directly into consumer-price inflation $P = \rho/\eta_*$ (Section 2.2; Table 4).
\item \textbf{Liquidity crises as endogenous accretion shocks and sectoral reach (Phenomenon 4)}:
Under monetary tightening or credit contraction, supersonic inward capital flight ($-\mathcal{M}_r > 1$) matching onto subsonic inner flow forms a spontaneous, wall-free \textbf{accretion shock}. Across the shock, Rankine--Hugoniot jump relations simultaneously decelerate money movement and jump funding pressure ($p_2/p_1 \gg 1$), while the dimensionless potential-to-thermal ratio $F_{\text{pot}} = \alpha i_{\text{eff}}/(c_{s,\text{in}}^2 r_0)$ classifies outcomes from soft landings and outer asset corrections to corporate credit crunches and systemic interbank freezes (Figures 3 and 4).
\end{enumerate}
Comparing the unscreened inverse-distance baseline ($r_s \to \infty$) with finite credit-monitoring screening length $r_s$ (Appendix B, Table B1) confirms that the transonic topology of all regimes arises from rotation and compressibility alone, whereas finite $r_s$ sets quantitative cycle elongation, bubble outflow share, and inward shock penetration.

Future work includes reconstructing $(r, \phi)$ empirically from firm transaction and payment networks and calibrating the non-adiabatic two-phase model of Section 5.3 for liquidity-trap stagnation and post-stimulus inflation hysteresis. More broadly, casting macroeconomics into conservative compressible fluid equations opens a path to applying theoretical and shock-capturing numerical tools from astrophysical fluid dynamics---including \textbf{viscous accretion disks} (angular-momentum transport across risk tiers), \textbf{multidimensional (2D/3D) and multi-fluid models} (sector coupling and counter-streaming cohorts), \textbf{magnetohydrodynamics} (credit-network tension), \textbf{radiation hydrodynamics} (fast non-local expectation fields), and \textbf{self-gravity} (endogenous market concentration).

\appendix
\setcounter{equation}{0}
\renewcommand{\theequation}{A\arabic{equation}}
\setcounter{table}{0}
\renewcommand{\thetable}{A\arabic{table}}
\section{Conservative 1D CEHD Euler System and Well-Balanced Numerical Scheme}
This appendix details the conservative 1D axisymmetric CEHD governing equations, injection and relaxation schedules, the spatial real-capacity ceiling profile, and the second-order well-balanced finite-volume scheme, boundary conditions, and grid-convergence tests used in the time-dependent simulations of Section 4 (Figure 3) and Appendix B (Table B1).

\subsection{Governing Conservative System, Schedules, and Supply-Capacity Profile}
Under the Yukawa-screened borrowing potential $\Phi(r; i_{\text{eff}}(t), r_s)$ of Eq. (19) for a single-phase ideal gas ($\gamma = 5/3$), we integrate the polar conservative 1D axisymmetric CEHD Euler equations for active money density $\rho(r,t)$, radial momentum density $\rho v_r$, angular momentum density $\rho\ell$ ($\ell = r v_\phi$), and radial total energy density $E = \rho e + \frac{1}{2}\rho v_r^2 = \frac{p}{\gamma - 1} + \frac{1}{2}\rho v_r^2$:

\begin{equation}\label{eq:A1}
\frac{\partial}{\partial t}\begin{pmatrix} r\rho \\ r\rho v_r \\ r\rho\ell \\ r E \end{pmatrix} + \frac{\partial}{\partial r}\begin{pmatrix} r\rho v_r \\ r(\rho v_r^2 + p) \\ r\rho v_r\ell \\ r v_r(E + p) \end{pmatrix} = \begin{pmatrix} r q_\rho \\ p + r\rho\left(\dfrac{\ell^2}{r^3} - \dfrac{\partial \Phi}{\partial r}\right) \\ r q_\rho\ell_{\text{inj}} + r\dot{L}_{\text{rot}} \\ r\rho v_r\left(\dfrac{\ell^2}{r^3} - \dfrac{\partial \Phi}{\partial r}\right) + \dfrac{r q_\rho T_0}{\gamma - 1} + r\dot{Q}_{\text{relax}} \end{pmatrix},
\end{equation}
coupled with the local real-supply relaxation equation Eq. (2) ($\partial_t\eta = [\eta_{\text{eq}}(\rho) - \eta]/\tau_\eta$, with saturation parameter $\rho_{\text{sat}} = 0.35\,\rho_0(r_{\text{eq},0})$). Here $\ell_{\text{inj}}(t) = \ell_t(t)$ is the specific angular momentum carried by newly injected credit, $\dot{L}_{\text{rot}} = -\nu_\ell(t)\rho[\ell - \ell_t(t)]$ relaxes specific angular momentum toward target $\ell_t(t)$ at rate $\nu_\ell(t)$, $\frac{r q_\rho T_0}{\gamma - 1}$ supplies injected money at baseline temperature $T_0 = c_{T0}^2$, and $\dot{Q}_{\text{relax}} = -\rho\bigl(T - T_{\text{env}}(t)\bigr)/\bigl[(\gamma - 1)\tau_{\text{th}}\bigr]$ represents Newtonian thermal relaxation toward ambient temperature $T_{\text{env}}(t)$ over timescale $\tau_{\text{th}} = 0.65\text{ yr}$.

Time schedules for the two runs are specified as follows. In Run A (tranquil free-oscillation run), $i_{\text{eff}}(t) = i_{\text{eff},0} = 5.20\%$ is held constant with all source and relaxation terms switched off ($q_\rho = 0,\ \nu_\ell = 0,\ \dot{Q}_{\text{relax}} = 0$), and the isothermal Boltzmann equilibrium $\rho_0(r) = \rho_0(r_{\text{eq},0})\exp\{-[\Phi_{\text{eff}}(r) - \Phi_{\text{eff}}(r_{\text{eq},0})]/T_0\}$ (normalized to $\rho_0(r_{\text{eq},0}) = 1$) is perturbed at $t = 0$ by the Gaussian radial velocity $v_r(r, 0) = +0.12\,c_{s0}\exp[-\frac{1}{2}((r - r_{\text{eq},0})/(0.35\,r_0))^2]$. In Run B (two-phase easing-to-tightening run, initialized at rest $v_r(r, 0) = 0$), smooth cosine ramps avoid artificial high-frequency acoustic noise from step discontinuities: during Phase 1 ($0 \le t < t_{\text{sw}} = 1.40\text{ yr}$), using ramp $s_1(t) = \frac{1}{2}[1 - \cos(\pi\min(1, t/0.38))]$ over $0.38\text{ yr}$, we set $i_{\text{eff}}(t) = (1 - s_1)i_{\text{eff},0} + 0.0385 s_1$, $\ell_t(t) = (1 + 0.04 s_1)\ell_0$, $\nu_\ell(t) = 0.35 s_1\text{ yr}^{-1}$, $T_{\text{env}}(t) = 1.05\,T_0$, and Gaussian credit injection $q_\rho(r, t) = 0.145\,s_1(t)\exp[-\frac{1}{2}((r - 1.85\,r_0)/(0.36\,r_0))^2]$; during Phase 2 ($1.40 \le t \le 7.0\text{ yr}$), using ramp $s_2(t) = \frac{1}{2}[1 - \cos(\pi\min(1, (t - 1.40)/0.35))]$ over $0.35\text{ yr}$, we transition to $i_{\text{eff}}(t) = 0.0385(1 - s_2) + 0.0545 s_2$, $\ell_t(t)/\ell_0 = 1.04(1 - s_2) + 0.85 s_2$, $q_\rho(r, t) = 0.145(1 - s_2)\exp[-\frac{1}{2}((r - 1.85\,r_0)/(0.36\,r_0))^2]$ (cumulative injected mass $\approx 32\%$ of initial disk mass), $\nu_\ell(t) = 1.35 s_2\text{ yr}^{-1}$, and $T_{\text{env}}(t) = 0.85\,T_0$.

To match seamlessly the three radial sector boundaries defined in Sections 3.2 and 4.1---the non-producing inner banking region $r \in [1.00, 1.46)\,r_0$, the real corporate production belt $r \in [1.46, 2.75)\,r_0$, and the outer risk-asset zone $r \ge 2.75\,r_0$---we prescribe the real supply ceiling $\eta_*(r)$ in Eq. (2) and evaluate the azimuthal cross-sectional real transaction activity index $Y(t)$ as

\begin{equation}\label{eq:A2}
\eta_*(r) = \frac{\eta_{*,0}}{\bigl[1 + e^{-(r - 1.46\,r_0)/(0.08\,r_0)}\bigr]\bigl[1 + e^{(r - 2.75\,r_0)/(0.08\,r_0)}\bigr]},
\end{equation}
\begin{equation}\label{eq:A3}
Y(t) \propto \int_{r_0}^{r_{\max}} \eta(r,t)\,v_\phi(r,t)\,dr.
\end{equation}
With $Y_0 \equiv Y(0)$ denoting the initial stationary-equilibrium value at $t = 0$, the constant scale factor $\eta_{*,0}$ cancels identically in $\Delta Y(t)/Y_0 \equiv [Y(t) - Y_0]/Y_0$ (because the integrand of Eq. (A3) is $\eta(r,t)v_\phi(r,t) = \eta(r,t)\ell(r,t)/r$, $\Delta Y(t)/Y_0$ in Run B reflects both advection/saturation changes in $\eta(r,t)$ and the prescribed target-turnover shifts [$+4\%$ in Phase 1, $-15\%$ in Phase 2], although the bulk of the $-64\%$ contraction at $t = 7.0\text{ yr}$ stems from depletion of $\eta$ out of the corporate belt). The domain $r \in [1.00, 12.90]\,r_0$ is discretized in baseline runs with $N_r = 1000$ uniform radial cells ($\Delta r = 0.0119\,r_0$; $N_r = 640$ in Run A), numerical vacuum floors $\rho_{\min} = 10^{-13}\,\rho_0(r_{\text{eq},0})$ and $T_{\min} = 0.50\,T_0$, and maximum timestep $\Delta t_{\max} = 0.016\text{ yr}$.

\subsection{Second-Order Well-Balanced Hydrostatic Reconstruction, Boundary Conditions, and Grid Convergence (Table A1)}
To capture both small-amplitude ring eigenmodes around a steep potential gradient (Run A) and strong transonic accretion shocks (Run B) with grid-converged accuracy in the same code, we combine an HLL approximate Riemann solver with a well-balanced Boltzmann hydrostatic reconstruction adapting the shallow-water principle of Audusse et al. \cite{ref44} to the polar isothermal equilibrium $\rho_0(r) \propto \exp[-\Phi_{\text{eff}}(r)/T_0]$. Because approximating the cell-interface potential by the maximum of adjacent cell-center potentials introduces $O(\Delta r)$ first-order truncation diffusion on a smooth potential $\Phi_{\text{eff}}(r)$, we evaluate the \textbf{exact interface potential $\Phi_{\text{eff}}(r_{j+1/2}; \ell_{j+1/2})$} directly at each cell interface $r_{j+1/2}$ using $\ell_{j+1/2} = \frac{1}{2}(\ell_j + \ell_{j+1})$, achieving both exact hydrostatic balance and second-order spatial convergence. Second-order MUSCL--minmod spatial reconstruction is applied to normalized logarithmic pressure residuals, paired with two-stage strong-stability-preserving (SSP) Runge--Kutta time integration ($\text{CFL} = 0.35$). In static-equilibrium preservation tests ($v_r = 0,\ N_r = 1000$), the maximum parasitic Mach number across the entire domain including boundaries remains $\max|\mathcal{M}_r| = 2.7 \times 10^{-15}$ (floating-point roundoff level) after $2\text{ yr}$ of integration.

For boundary conditions, Run A imposes zero-mass-flux reflecting boundaries at both ends to measure trapped ring oscillation periods. In Run B, the outer boundary $r = r_{\max}$ imposes free outward outflow ($v_r(r_{\max}) \ge 0$, prohibiting artificial inflow), while $r = r_0$ is treated not as a rigid reflecting wall ($v_r = 0$) but as a permeable \textbf{subsonic accretion-sink boundary} ($v_r(r_0) \le 0,\ |\mathcal{M}_r(r_0)| \le 0.25$) representing finite drainage capacity into the central settlement reservoir ($r < r_0$). Including cumulative boundary fluxes over $0 \le t \le 7.0\text{ yr}$ ($N_r = 1000$), the relative conservation error of total money mass is $1.6 \times 10^{-16}$ (roundoff level).

Finally, Table A1 verifies spatial grid convergence across three resolutions for baseline $r_s = 3.60\,r_0$ alongside an independent Rusanov (local Lax--Friedrichs) finite-volume solver without hydrostatic reconstruction ($N_r = 1280 / 2000$). All diagnostic quantities agree to two to three significant digits between $N_r = 1000$ and $N_r = 2000$ and are consistent with the independent solver.

\begin{table}[htbp]
\caption{Grid-convergence test and independent Rusanov solver cross-check for primary Run A and Run B diagnostics (baseline $r_s = 3.60\,r_0$)}
\label{tab:A1}
\centering
\begin{tabular}{@{} >{\raggedright\arraybackslash}p{0.33\textwidth} >{\raggedleft\arraybackslash}p{0.13\textwidth} >{\raggedleft\arraybackslash}p{0.135\textwidth} >{\raggedleft\arraybackslash}p{0.13\textwidth} >{\raggedleft\arraybackslash}p{0.165\textwidth} @{}}
\hline
\textbf{Diagnostic Quantity (baseline $r_s = 3.60\,r_0$)} & \textbf{Coarse ($N_r = 320 / 500$)} & \textbf{Baseline ($N_r = 640 / 1000$)} & \textbf{Fine ($N_r = 1280 / 2000$)} & \textbf{Independent Rusanov ($N_r = 1280 / 2000$)} \\
\hline
\textbf{Run A} center-of-mass period $T_{\text{cycle}}$ [$\text{yr}$] & $8.53$ & $8.55$ & $8.56$ & $8.56$ \\
\textbf{Run B} Phase 1 real-activity peak $\max\Delta Y/Y_0$ [$\%$] & $+2.96$ & $+3.03$ & $+3.04$ & $+3.04$ \\
\textbf{Run B} outer-asset peak multiple $\max M_{\text{out}}/M_{\text{out}}(0)$ & $49.3$ & $48.1$ & $48.0$ & $48.4$ \\
\textbf{Run B} outer-asset peak share $\max M_{\text{out}}/M_{\text{tot}}$ [$\%$] & $32.6$ & $33.6$ & $33.5$ & $33.2$ \\
\textbf{Run B} real-activity change at $t = 7.0\text{ yr}$, $\Delta Y(7)/Y_0$ [$\%$] & $-64.7$ & $-64.0$ & $-63.8$ & $-64.2$ \\
\textbf{Run B} shock radius at $t = 7.0\text{ yr}$, $r_{\text{sh}}(7)/r_0$ & $1.54$ & $1.55$ & $1.56$ & $1.65$ \\
\hline
\end{tabular}
\end{table}
\setcounter{equation}{0}
\renewcommand{\theequation}{B\arabic{equation}}
\setcounter{table}{0}
\renewcommand{\thetable}{B\arabic{table}}
\section{Sensitivity to the Credit-Monitoring Screening Length $r_s$}
To separate universal consequences of rotation and compressibility from quantitative screening effects, Table B1 compares the unscreened disk of Section 3 ($r_s \to \infty,\ \xi_0 = 0$) against finite screening lengths ($r_s / r_0 = 10.0,\ 3.60,\ 2.40$, i.e., $\xi_0 = 0.18,\ 0.50,\ 0.75$). All four cases hold fixed $r_{\text{eq},0} = 1.80\,r_0$, $T_{\text{orb}} = 6.10\text{ yr}$ ($\ell_0 = 3.34\,r_0^2/\text{yr}$), $i_{\text{eff},0} = 5.20\%$, $c_{T0} = 0.195\,r_0/\text{yr}$, and the Run A/B schedules of Table 2, recalibrating only $\alpha(r_s)$ via Eq. (20) ($T_{\text{cycle}}$ is measured from downward zero-crossings of $v_{\text{cm}}(t)$; steady thresholds use the $(c_{s,\text{in}}, \ell_{\text{in}})$ normalization of Section 4.3 with $\mathcal{M}_{\text{core}} = 0.35$; and Run B shock positions $r_{\text{sh}}$ are evaluated at $t = 7.0\text{ yr}$).

\begin{table}[htbp]
\caption{Sensitivity of oscillation periods, critical bubble rates, outer-asset outflow share, and shock thresholds to the credit-monitoring screening length $r_s$ (fixed $r_{\text{eq},0} = 1.80\,r_0,\ T_{\text{orb}} = 6.10\text{ yr},\ i_{\text{eff},0} = 5.20\%$)}
\label{tab:B1}
\centering
\begin{tabular}{@{} >{\raggedright\arraybackslash}p{0.165\textwidth} >{\raggedright\arraybackslash}p{0.155\textwidth} >{\raggedright\arraybackslash}p{0.175\textwidth} >{\raggedright\arraybackslash}p{0.17\textwidth} >{\raggedright\arraybackslash}p{0.20\textwidth} @{}}
\hline
\textbf{Screening Length $r_s$ ($\xi_0$)} & \textbf{$T_{\text{epi}}$ / Run A $T_{\text{cycle}}$} & \textbf{Tranquil $r_X$ ($r_{\text{hill}}$); $i_{\text{eff,OX}}$ ($i_{\text{eff,crit}}$)} & \textbf{Run B Peak $M_{\text{out}}/M_{\text{tot}}$ (Multiple)} & \textbf{Steady $(F_{\text{cusp}}, F_{\text{belt}}, F_{\text{core}})$; Run B $r_{\text{sh}}(7\text{ yr})$} \\
\hline
\textbf{$r_s \to \infty$ ($\xi_0 = 0$, \S{}3)} & $6.10$ / $7.11\text{ yr}$ & $160.8\,r_0$ (---); $1.09\%$ ($0\%$) & $21.4\%$ ($147.9\times$ of $0.20\%$) & $(8.20,\ 10.82,\ 23.37)$; $2.08\,r_0$ \\
\textbf{$r_s = 10.0\,r_0$ ($\xi_0 = 0.18$)} & $6.19$ / $7.31\text{ yr}$ & $27.9\,r_0$ ($52.0\,r_0$); $1.68\%$ ($1.10\%$) & $23.3\%$ ($123.2\times$ of $0.26\%$) & $(6.47,\ 8.29,\ 14.35)$; $1.95\,r_0$ \\
\textbf{$r_s = 3.60\,r_0$ ($\xi_0 = 0.50$, Table 2)} & $6.68$ / $8.55\text{ yr}$ & $10.4\,r_0$ ($12.9\,r_0$); $3.10\%$ ($2.82\%$) & $33.6\%$ ($48.1\times$ of $0.92\%$) & $(6.49,\ 7.26,\ 10.79)$; $1.55\,r_0$ \\
\textbf{$r_s = 2.40\,r_0$ ($\xi_0 = 0.75$)} & $7.41$ / $11.13\text{ yr}$ & $6.18\,r_0$ ($6.98\,r_0$); $4.02\%$ ($3.84\%$) & $48.1\%$ ($9.1\times$ of $6.67\%$; barrier lost) & $(6.88,\ 7.22,\ 9.78)$; $1.33\,r_0$ \\
\hline
\end{tabular}
\end{table}
\begin{enumerate}
\item \textbf{Topological universality}: Even at $r_s \to \infty$, the 1D Euler solver reproduces damped ring oscillations (Run A), easing-driven outer expansion (Run B Phase 1), and a wall-free accretion shock upon tightening (Run B Phase 2: $r_{\text{sh}} = 2.08\,r_0,\ p_2/p_1 \approx 67$), confirming that none of the three regimes depends on assuming a Yukawa functional form.
\item \textbf{Two-stage period elongation}: Finite ring width in the asymmetric Keplerian well already stretches $T_{\text{cycle}}$ to $7.11\text{ yr} > T_{\text{orb}} = 6.10\text{ yr}$ at $r_s \to \infty$, while shortening $r_s$ compounds Eq. (21) ($T_{\text{epi}} = 6.19 \to 7.41\text{ yr}$) with outer-slope flattening to lengthen $T_{\text{cycle}}$ monotonically to $11.13\text{ yr}$.
\item \textbf{Bubble thresholds and outer outflow share}: Shortening $r_s$ pulls $r_X$ and $r_{\text{hill}}$ inward and raises $i_{\text{eff,OX}}$ ($1.09\% \to 4.02\%$), increasing the peak outer risk-asset share under the same $3.85\%$ rate cut from $21.4\%$ to $48.1\%$ (with full Roche-barrier collapse $i_{\text{eff}} < i_{\text{eff,crit}}(1.04\ell_0) = 4.15\%$ at $r_s = 2.40\,r_0$).
\item \textbf{Inward shock penetration}: Shorter $r_s$ monotonically lowers the steady thresholds $(F_{\text{belt}}, F_{\text{core}})$ from $(10.82, 23.37)$ to $(7.22, 9.78)$ and shifts the $t = 7.0\text{ yr}$ Run B shock inward from the corporate belt ($2.08\,r_0$) into the bank core ($1.33\,r_0$).
\end{enumerate}

\ack{Claude Fable 5.2, Gemini 4 Carbon, and GPT6.3 Astra were used to translate the author's original Japanese manuscript into English and to write the scripts for the analysis and the figures. Responsibility for the final manuscript lies entirely with the author.}

\funding{K.W. acknowledges support from JSPS KAKENHI grant No. 25H00671.}

\section*{Conflict of interest}
The author declares no conflict of interest.

\data{The data that support the findings of this study are openly available at the following URL/DOI: \url{https://doi.org/10.5281/zenodo.25434542} \cite{ref52}.}

\bibliographystyle{iopart-num}
\bibliography{references}

\end{document}